**Article title**
# PowerRAID: An Open Hardware Backplane for Repurposed Server Power Supplies in GPU Research Workstations

**Authors**
Azalea Gui* and Mehrdad Kazerani

**Affiliations**
Department of Electrical and Computer Engineering,
University of Waterloo, 200 University Avenue West,
Waterloo, ON N2L 3G1, Canada

**Corresponding author’s email address**
azalea@hydev.org

**Abstract**
Power supply units (PSUs) for servers are engineered for high efficiency and long service life, but the servers they power are retired long before the PSUs wear out. Even though the retired PSUs are healthy, their vendor-specific connectors and 12V-only bus make them incompatible with desktops and workstations, so they become abundant e-waste. At the same time, GPU-accelerated research workstations can easily demand 1800W or more, and new PSUs capable of that power with decent efficiency and reliability are prohibitively expensive. This work presents PowerRAID, a low-cost managed backplane that repurposes three retired PS-2122-3H server PSUs into a single ATX/EPS power array rated for up to 1800W with configurable redundancy or efficiency modes. The backplane joins the 12V outputs onto a shared droop-sharing bus, generates the required 5V, 3.3V, and standby rails, and uses an ESP32-S3 embedded controller for per-slot control, telemetry, and an efficiency-aware active-count policy that selects the number of active supplies at any load to minimize wall input power. The array delivers over 1800W DC, reaches 94.6% efficiency at the load terminals, and maintains ATX-compliant 12V during redundant-mode AC disconnections. It powered a dual-V100 workstation for 34 consecutive days, including an hour of nanoGPT training.

# Specifications table

Table 1: PowerRAID specifications.

| **Hardware name** | **PowerRAID: a managed three-slot backplane for repurposed hot-plug server power supplies** |
| --- | --- |
| **Subject area** | • *Engineering and material science*<br>• *Educational tools and open source alternatives to existing infrastructure* |
| **Hardware type** | Electrical engineering and computer science |
| **Closest commercial analog** | No direct 1:1 commercial analog is available. The closest matches in each aspect of this project are:<br>• Redundancy: FSP Twins PRO 900W (1+1 hot-swap ATX) 842.82 CAD<br>• Power Output: Silverstone HELA 2050W 835.04 CAD |
| **Open source license** | **CERN-OHL-P-2.0** for hardware design files (KiCad, STEP, DXF)<br>**Apache-2.0** for firmware and software<br>**CC-BY-4.0** for documentation, data, analysis scripts, and figures |
| **Cost of hardware** | Per-unit prototyping BOM cost: 551.71 CNY (116.64 CAD)[1] |
| **Source file repository** | Zenodo: https://doi.org/10.5281/zenodo.24285256<br>GitHub: https://github.com/MaigoLabs/PowerRAID |
| **OSTRL** | Level 5 |

[1] In this paper, currency amounts are written with the ISO code after the amount, e.g. “1 CAD” and “1 CNY”.

# 1. Hardware in context

Server power supply units (PSUs) are built to be efficient, robust, and continuously powered for 5-10 years [1], [2]. However, the servers that they power are designed to live for only 3-5 years [3], and are often decommissioned and practically obsolete long before the PSUs break. Since new servers are always built with new PSUs, the old PSUs on decommissioned servers are usually discarded as e-waste, even though they are still very capable. However, since these PSUs are designed for specific servers [2], [4], [5], their connector is physically and electrically incompatible with the connectors expected by a PC motherboard and its peripherals [6]. These factors make them extremely cheap and abundant (68 CNY each for the LiteOn PS-2122-3H in 2026), but also difficult to reuse.

Recent developments in machine learning and AI have increased the demand for power-hungry workstations that run multiple GPUs and accelerators. A typical workstation with 4 GPUs can easily require 1800W or more. For example, a workstation with an AMD EPYC 7532 CPU and 4 NVIDIA RTX 5080 GPUs can consume up to 1640W at full load for CPU and GPUs alone, and close to 1800W when combined with other components. Since academic lab budgets are often limited, it is difficult to find low-cost and reliable solutions that can power these workstations.

A proprietary non-redundant 2050W supply is listed at 835.04 CAD (failing at reliability) [7], while a 900W redundant solution costs 842.82 CAD (failing at raw power output) [8]. There exist many open-source solutions that convert a single server PSU to ATX-compatible output [9], [10], [11], but since decommissioned PSUs are more prone to failure than new ones, using one single repurposed PSU is not reliable.

Additionally, the power draw of GPU research workstations is highly bimodal: During most of the time, they are either idle (e.g., on vacations, overnight, or between development cycles), or running at full load (e.g., during training and evaluation experiments). However, server PSUs are very inefficient at light load (<20%) due to switching overhead [12], [13]. This means that an always-on multi-PSU solution will be inefficient during idle periods, and dynamic active-PSU shedding is needed to improve efficiency. Many existing research and commercial systems have implemented similar active-PSU shedding approaches [14], [15], [16], [17], [18], [19].

In this project, we designed a low-cost managed backplane that combines 3 retired server PSUs in droop sharing [20], into a robust and efficient power supply array that can power regular ATX lab workstations of up to 1800W with N+1 redundancy. This project allows the reuse of these otherwise e-waste PSUs, and provides a low-cost, high-efficiency, high-reliability, and high-wattage power supply for power-demanding lab workstations.

# 2. Hardware description

In this section, we detail the technical design, comparison with existing methods, and potential applications of the PowerRAID system.

Before describing the hardware, it is important to clarify some terminology. In this paper, we use the term “server PSU” or “PSU” to refer to an individual server power supply unit, the term “backplane” or “PCB” to refer to the PowerRAID PCB that connects multiple server PSUs together and provides ATX-compatible output, the term “enclosure” to refer to the physical case that houses the backplane and PSUs, and the term “PowerRAID” to refer to the entire system, which consists of the backplane, 3 server PSUs, and the enclosure. A photo of the complete system is shown in Figure 1 and Figure 5.

For currency, we write the ISO code after the amount: “1 CAD” for Canadian dollars and “1 CNY” for Chinese yuan.

For researchers interested primarily in the application aspect (laboratory deployment and compute workflows), Section 2.6 summarizes the potential applications of the PowerRAID system.

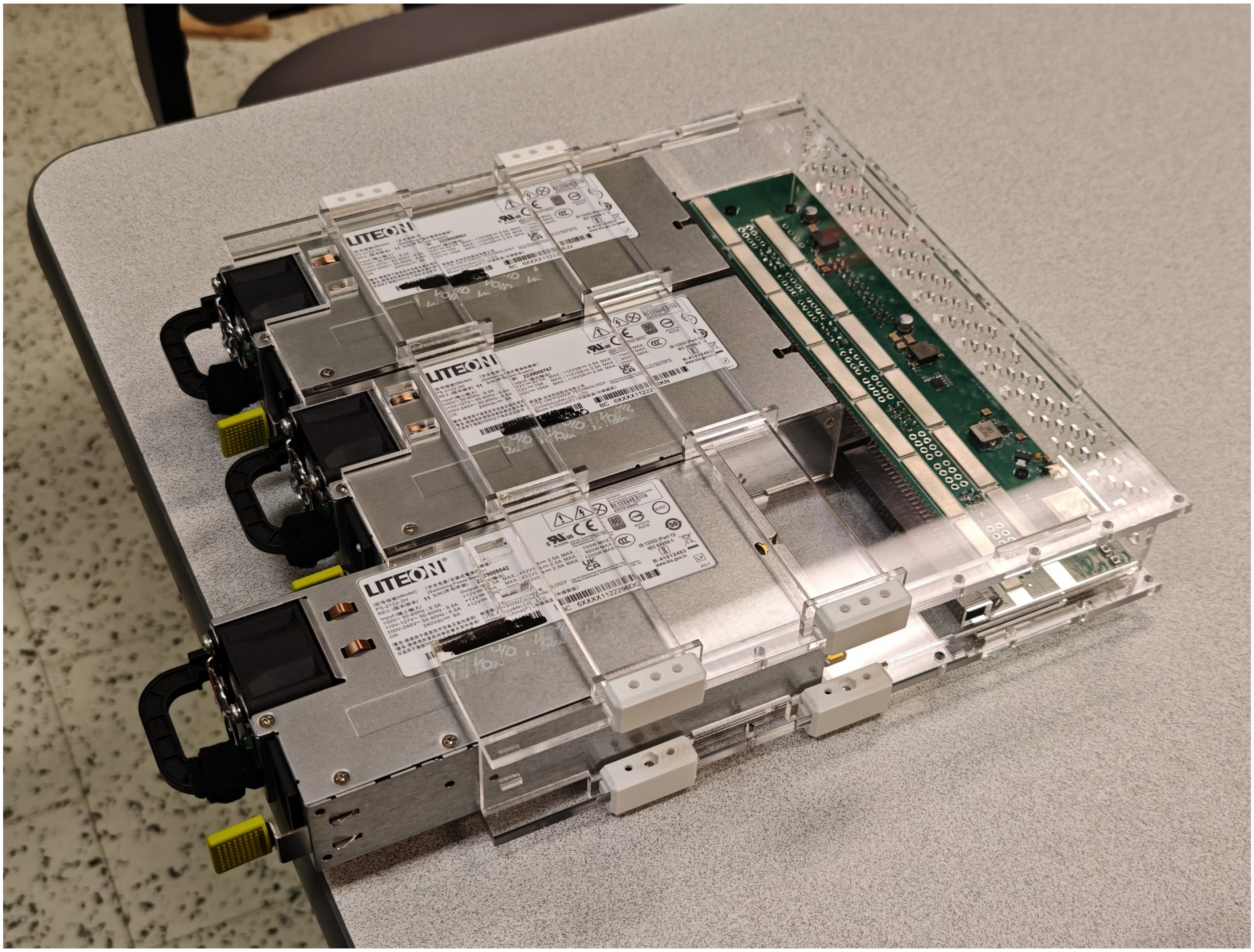

Figure 1: Three LiteOn PS-2122-3H modules inserted in the assembled PowerRAID system.

### *Power backplane design and server-PSU interface*

The backplane PCB is designed in KiCad [21] and produced by JLCPCB [22]. It consists of:

- 3 board-edge connectors for the server PSUs
- 12 EPS power output connectors for powering the workstation CPU and GPUs
- 1 ATX 24-pin power output connector for powering the workstation motherboard
- 1 Molex 4-pin power output connector for powering external storage and fans
- 2 NAE12S20-C DC buck modules for 12V to 5V and 3.3V (20A) conversion.
- 1 TPS386000 supervisory IC to monitor the 12V, 5V, and 3.3V rails and signal PWR_OK.
- 1 TPS56628 DC buck module for 12VSB to 5VSB (6A) standby conversion.
- 1 AMS1117 linear regulator for 5VSB to 3.3VSB (1A) to power the microcontroller.
- 1 TXS0102 for level-shifting the I2C signals from PSU 5V to microcontroller 3.3V.
- 1 ESP32-S3-WROOM-1 module for embedded control, telemetry, and WiFi connectivity.
- 1 USB port for initial firmware flashing and connecting to WiFi.

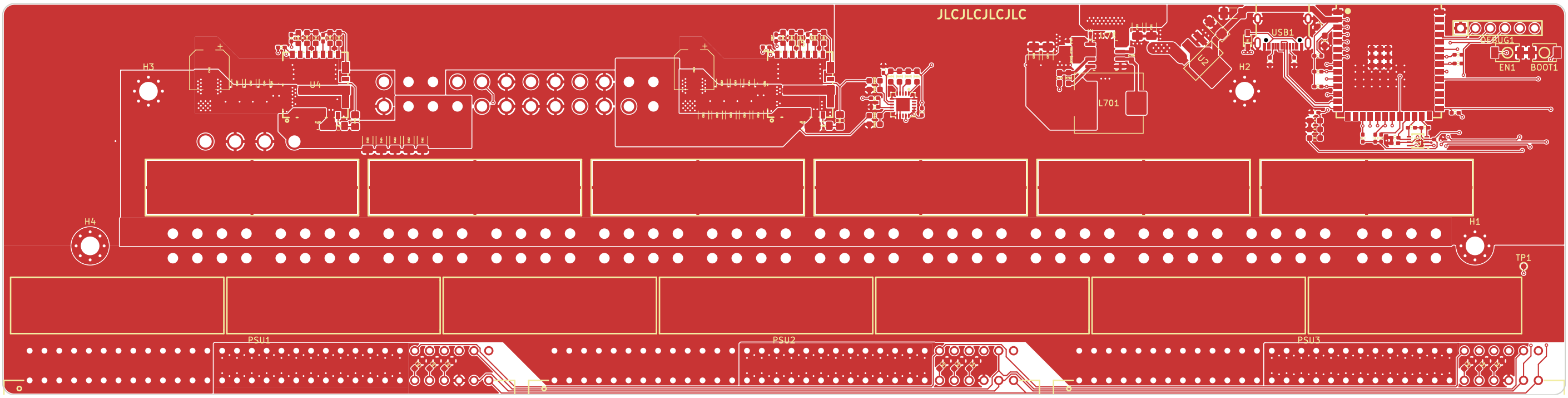

Figure 2: PowerRAID backplane PCB layout (front copper).

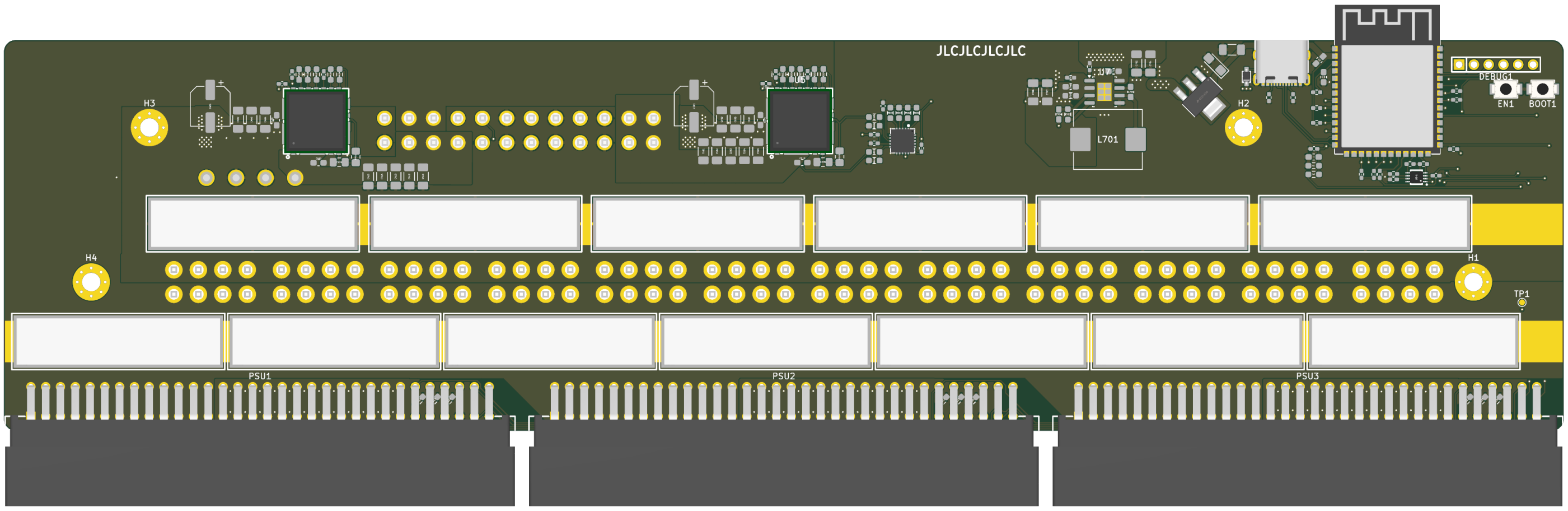

Figure 3: Rendered view of the assembled backplane.

The layout of the PCB (Figure 2, Figure 3) uses a 4-layer stackup with 1oz copper for the top and bottom layers. The 4-layer stackup allows us to use the top and bottom layers as mostly uninterrupted power distribution, and use the inner layers for signal routing. We selected 1oz because for low-volume production, it is more economical to use 1oz with a copper busbar than a 2oz copper PCB. The white bars on Figure 3 are the reflow-soldered copper bars that act as a busbar and provide a low-resistance path for the current. The output EPS ports are placed in between the 12V and return busbars for minimum distance. Most components are placed on the top layer because single-side SMT assembly is significantly cheaper than double-side in low-volume production.

We used 90-degree board-edge connectors because this creates an air intake path not blocked by the backplane, and the airflow over the busbars will also help to cool the backplane. The board-edge pinout of this family of LiteOn PSU (PS-2122/2751) [4] matches HP DPS-1200FB [23] and Murata D1U86 [2] (which is publicly documented). Even though there is no cross-vendor standard for this pinout, it is commonly named “CSPS” in the surplus market and DIY community, which should not be confused with the incompatible LiteOn CRPS [5] or M-CRPS [1] pinouts. In case it becomes expensive to source these specific LiteOn PSUs in the future, it would be simple to adapt the hardware design to other pinouts.

We selected an ESP32-S3-WROOM-1 module as the embedded controller because it features a built-in WiFi radio for wireless connectivity, and two 240MHz cores which help in running background tasks like telemetry collection. The ESP32-S3 asserts `PSON#` to enable the 12V output, and the TPS386000 supervisor releases `PWR_OK` once the 12V, 5V, and 3.3V rails are all in regulation.

### *Active-count control policy*

The efficiency of any PSU is highly dependent on the load. For example, our experiments show that, on a single PSU, the PS-2122-3H[2] has only 69% efficiency at 6.5% load, while it reaches 89% at 99.6% load, and 92% at 69% load.

[2] Note that the PS-2122-3H module is rated for 1200W at 220V AC and 900W at 120V AC. Two input modes produce different efficiency profiles. They are powered by 120V AC in our experiments.

Because the efficiency profile is nonlinear, the total efficiency of the system depends on how many PSUs are active at a given load. For example, at 10W load, the system is most efficient with 1 active PSU, and will incur a larger loss when two or three PSUs are active. By contrast, at 1800W load, the system is most efficient with 3 active PSUs, and will be slightly less efficient with 2 active PSUs.

Therefore, we designed the active-count control policy to maximize the efficiency of the system at any given load. The measured efficiency curves of all 3 active-counts are entered into the firmware, and the firmware selects the active count that is most efficient at the current load.

## *Firmware, dashboard, and data-collection stack*

The firmware for the PowerRAID backplane is written in C++ using the Arduino framework [24] with PlatformIO [25], targeting the ESP32-S3-WROOM-1 module. The firmware communicates with the PSU over a proprietary LiteOn I2C register interface (documented in [4]) that is incompatible with standard PMBus [26], [27]. It collects telemetry data in an interleaved fashion between 3 PSUs as shown in Figure 4, with an 80-ms delay between each request for each PSU due to a documented limitation in the LiteOn datasheet [4]. It also controls the PSUs by writing to the LiteOn registers and driving the `PSON#` pin for each PSU, and implements the active-count control policy described in Section 2.2.

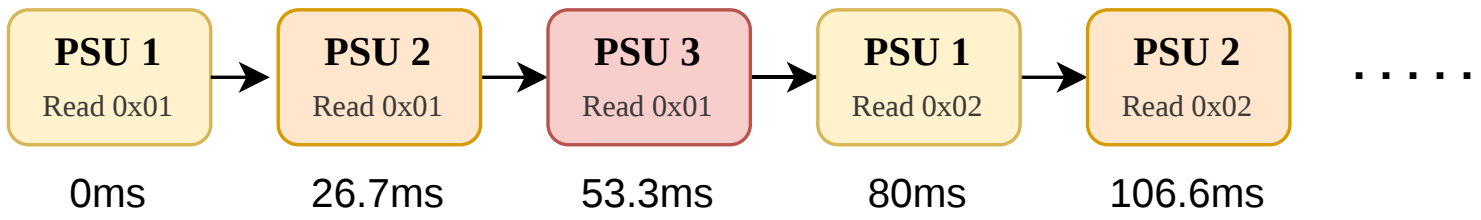

Figure 4: Interleaved polling of the 3 PSUs for telemetry data collection.

Additionally, the firmware connects to WiFi using a USB-serial command, and provides a web dashboard for controlling the settings and viewing telemetry. The web dashboard is written in Svelte [28], and communicates to the firmware via HTTP API. The firmware can also be configured to send the telemetry data to InfluxDB [29] using the credentials configured on the web portal. We also implemented OTA firmware updates that maintain DC output throughout the update and controller restart, allowing the firmware to be updated without shutting down the workstation.

## *Mechanical enclosure*

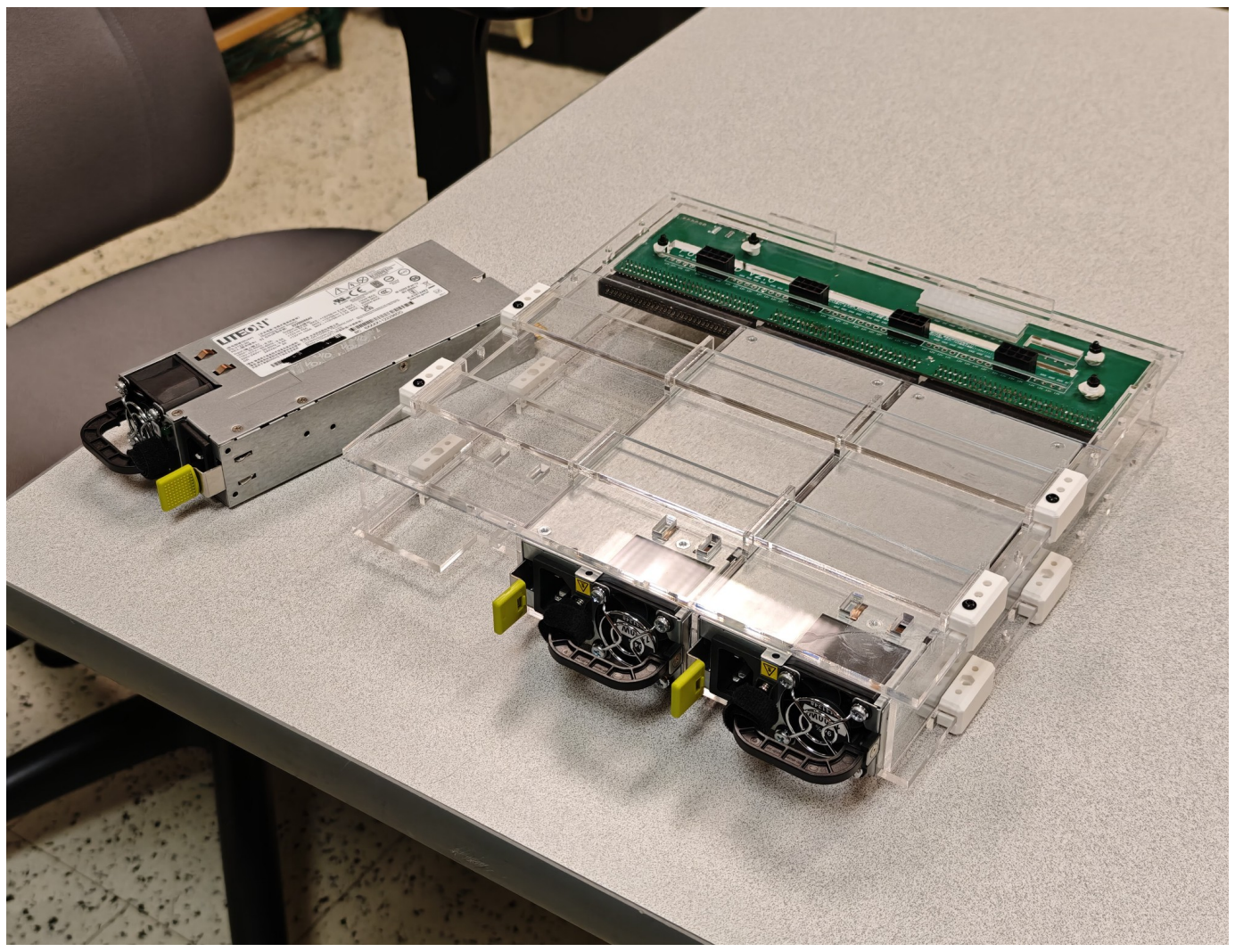

Figure 5: The assembled system with one PSU module withdrawn.

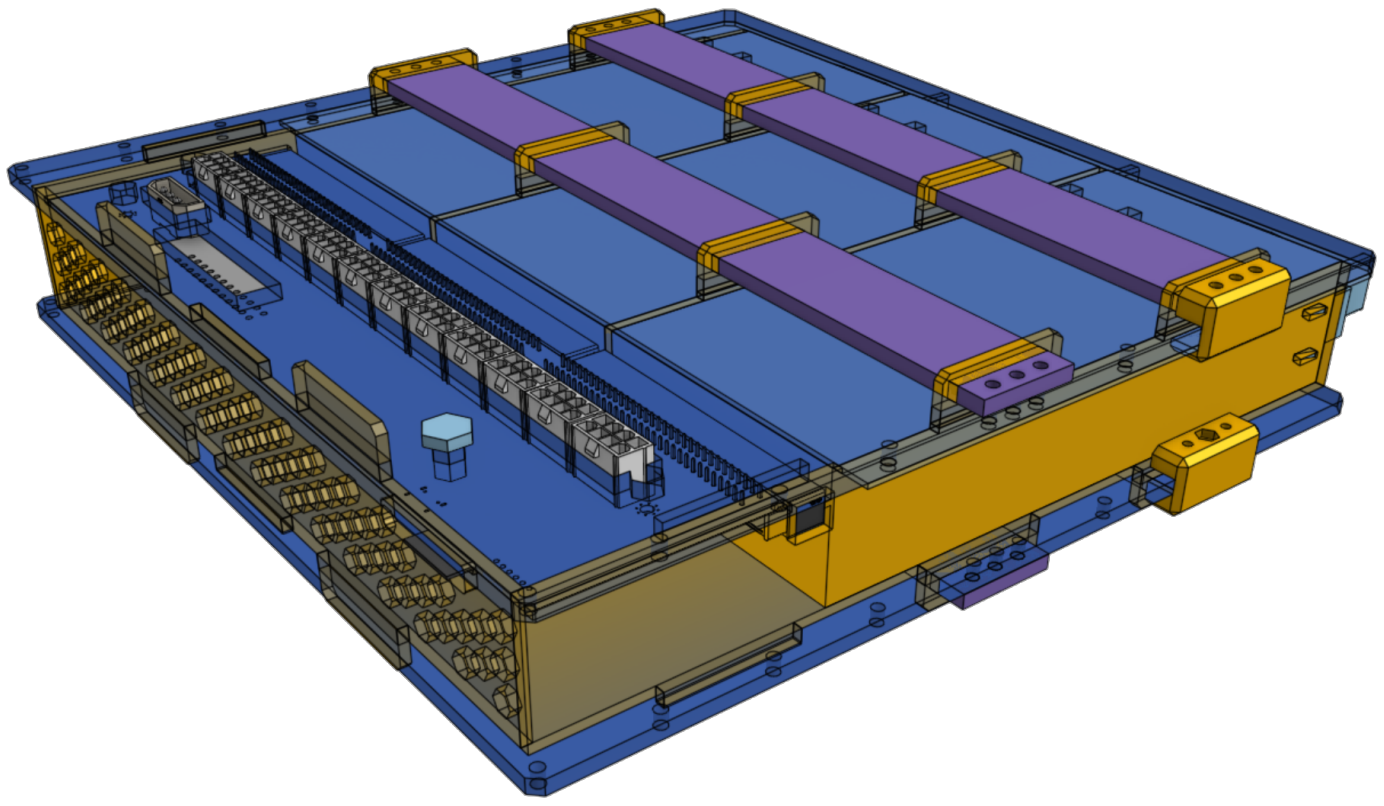

Figure 6: Perspective render of the same assembly in Onshape. Different acrylic layers are colored differently.

The mechanical enclosure is designed in Onshape [30]. Figure 6 shows a render of the system in Onshape. The backplane and the three PSUs are housed in an enclosure assembled from laser-cut acrylic panels with interlocking tabs and four crossbars. This design protects any high-current bus from being exposed in operation and acts as a structural support during handling. The panels are cut from 4.5 mm, 3.0 mm, and 1.5 mm sheets.

We considered alternatives such as a 20x20mm aluminium extrusion frame, which would be more robust, but would be too bulky as the system height will increase by 85% (from 47mm to 87mm). We also considered a weld-on acrylic frame which would be more compact than the current interlock mechanism, but it would lack serviceability after assembly.

## *Comparison with existing methods and systems*

None of the solutions discussed in Section 1 combines large power output, redundancy (reliability), telemetry, efficiency, and cost-effectiveness in one system like PowerRAID.

The open-source CSPS-to-ATX converters [9], [10], [11] are able to convert a single refurbished server PSU to ATX-compatible output. They provide large power output, efficiency, and cost-effectiveness, but they do not provide reliability and telemetry.

The proprietary FSP Twins PRO 900W provides redundancy and telemetry through proprietary software, but it is not cost-effective and does not provide efficiency at light loads, and 900W is often not enough to power GPU workstations. The Silverstone HELA 2050W provides high power output and efficiency, but it is not cost-effective and does not provide redundancy or telemetry.

The closest match to our project is a proprietary DIY backplane that combines 3 CRPS modules into ATX-compatible output [31]. It provides large power output, redundancy, and efficiency, but it does not include telemetry and control, does not have proper documentation of testing and which PSU modules are supported, does not provide a safe enclosure, and is expensive for a DIY solution (270 EUR = 427.74 CAD for the board, without PSU modules and cables).

In terms of ease-of-use, it is difficult to measure the ease-of-use for an open-hardware solution that requires hardware DIY experience to produce and assemble, and ease-of-use comparisons between *assembling* a DIY system and *buying* a pre-assembled store-shelf system is not meaningful. However, we do believe that, in the assembled state, the PowerRAID system is as easy to use as other server-PSU or redundant power supply solutions. Though, it will be harder to use than a single standard ATX power supply, because ATX power supplies can fit into a standard computer case designed around them, while PowerRAID and other server-PSU and redundant power supply systems cannot.

## *Potential applications*

This system is designed to power GPU research workstations that support parallelizable compute workloads such as:

- **Machine Learning and AI Research:** Thanks to its 1800W raw output and dynamic idle shedding, it can power multi-GPU platforms for deep learning training and inference while minimizing energy waste when idle.

- **Long-Duration Scientific Simulations:** Because of its redundancy, it can support long-running scientific simulations that cannot tolerate a power supply failure mid-run. Examples include computational chemistry, quantum physics, fluid dynamics, and climate modeling.

- **ML/AI Application Deployments:** ML inference services often experience fluctuating demand throughout the day. Its automatic active-count policy can keep the system efficient both during idle and peak demands. Examples include real-time medical classification, voice recognition, and audio processing services.

- **Workstation Power Profiling:** Its telemetry feature can be used to profile, diagnose, and benchmark the real-time power draw and compute-per-watt efficiency of compute systems.

Aside from GPU compute workloads, it can theoretically also be used to power other high-current 12V DC systems, such as LED lighting, high-volume audio systems, or CNC machines. However, these are not the applications that we designed for and they have not been tested.

## 3. Design files summary

The design and manufacturing files detailed in the table below are available in the Zenodo repository at https://doi.org/10.5281/zenodo.24285256, and GitHub at https://github.com/MaigoLabs/PowerRAID.

The mechanical enclosure is designed in Onshape [30], a cloud-based CAD tool created by former SolidWorks engineers. Because it is strictly cloud-based, native offline-editable Onshape source files cannot be downloaded. However, you can view the online document[3] or make a copy to edit it.

Table 2: Design files and their locations.

| Design filename | Description | Open source license | Location of the file |
| --- | --- | --- | --- |
| KiCad-Src.zip | KiCad Schematic & PCB Source | CERN-OHL-P-2.0 | GitHub & Zenodo |
| V2-PCB.zip | PCB Production File (Gerbers, Pos, BOM) | CERN-OHL-P-2.0 | GitHub & Zenodo |
| Enclosure.zip | 3D Models & DXF | CERN-OHL-P-2.0 | GitHub & Zenodo |
| Onshape document | 3D Model Sources | CERN-OHL-P-2.0 | Onshape document |
| firmware.zip | Compiled firmware | Apache-2.0 | GitHub & Zenodo |
| firmware | Firmware source | Apache-2.0 | GitHub & Zenodo |
| pramon | Web UI source | Apache-2.0 | GitHub & Zenodo |
| Analysis.zip | Evaluation data and analysis scripts | CC-BY-4.0 | GitHub & Zenodo |

## 4. Bill of materials summary

There are two separate Bill of Materials (BOM) files for this project. The BOM contained within V2-PCB.zip contains the KiCad-exported list of all components soldered onto the PowerRAID backplane. This file is intended for submission to PCB assembly and manufacturing purposes, and is not intended for general readers.

The complete Bill of Materials intended for the readers, including the PowerRAID backplane, external modular cabling, surplus server power supplies, and acrylic enclosure is provided in Table 3 and Table A.1 of this paper. The production BOM lists the design specifications, whereas the reader BOM reflects purchased substitutes where applicable. For example, C511–C515 were specified as 47 µF, 6.3 V X7S capacitors but purchased as 47 µF, 16 V X7R capacitors.

[3] Available at: https://cad.onshape.com/documents/740d641897b2359339c9fbf7. The original parametric design and the archived STEP and DXF files are licensed under CERN-OHL-P-2.0. Access to the online document is also subject to the Onshape Terms of Use.

Table 3: Bill of materials for one PowerRAID system.

| Designator | Component | # | Unit cost (CNY) | Total cost (CNY) | Source of materials[4] |
| --- | --- | --- | --- | --- | --- |
| PCB | 4-layer FR-4 (268x67mm, 1oz/0.5oz) | 1 | 12.03 | 12.03 | JLCPCB |
| SMT Components | Surface-mount PCBA parts (see Appendix) | 1 set | 75.00 | 75.00 | JLCPCB / LCSC / Taobao (see Appendix) |
| PSU1–PSU3 | 64-pin card-edge sockets (ER64BGFBK) | 3 | 2.50 | 7.50 | Taobao 1001452689480 |
| CPU1–CPU12 | 8-pin EPS-12V Mini-Fit Jr. headers | 12 | 0.50 | 6.00 | Taobao 635774469968 |
| J1 | ATX 24-pin through-hole header | 1 | 1.00 | 1.00 | Taobao 563722677525 |
| CN1 | Molex 4-pin peripheral header | 1 | 0.65 | 0.65 | Taobao 926435707845 |
| PSU Modules | Recycled Lite-On PS-2122-3H PSUs | 3 | 67.50 | 202.50 | Taobao 692953051076 |
| Cabling Set | ATX-24 (100cm), 4x EPS (80cm), Molex to SATA, Molex Extension | - | 112.00 | 112.00 | 666566521699, 651160625826, 651462829861, 826099846933 |
| Enclosure | Laser-cut acrylic sheets (1.5, 3.0, 4.5mm) | 1 set | 134.01 | 134.01 | UWaterloo EMS |
| Printed parts | PETG standoff nuts, crossbar endcaps | 1 set | 0.61 | 0.61 | PETG filament (892441909340) |
| PCB screws | M3 × 8 mm screws | 4 | 0.0318 | 0.13 | Taobao 623137287997 |
| Endcap screws | M3 × 16 mm screws | 8 | 0.0354 | 0.28 | Taobao 623137287997 |

The per-unit material cost is 551.71 CNY (116.64 CAD) at 1 CAD = 4.73 CNY exchange rate. All prices are based on purchase records except screws (which are entered at current market rates). The 112 CNY cable set is dependent on the workstation configuration and may vary between installations.

In addition to per-unit component costs, manufacturing the initial prototype batch via JLCPCB cost 484.50 CNY (102.43 CAD), covering five bare boards and two SMT-assembled backplanes:

- **PCB Fabrication (5 pcs):** 210.15 CNY (44.43 CAD) – 150.00 CNY one-time 4-layer engineering/tooling fee + 60.15 CNY substrate fee (12.03 CNY/board).

- **SMT Assembly & Sourcing (2 pcs):** 274.35 CNY (58.00 CAD) – 50.00 CNY machine setup fee + 85.00 CNY feeder loading fee + 40.00 CNY QFN X-ray inspection + 5.20 CNY nitrogen reflow + 4.78 CNY solder pad fee + 89.37 CNY factory-stocked SMD components (included in BOM).

The 325.00 CNY in engineering and feeder setup fees are non-recurring prototype overheads that will amortize across larger production quantities, and the 175.00 CNY one-time assembly fee within that 325.00 CNY do not apply for researchers assembling boards manually.

In this prototype, 57 components (19 SKUs) outside of the JLCSMT essential library were soldered manually due to budget constraints. Since JLCSMT charges 20 CNY feeder setup fee for each SKU outside of its essential library of common parts, mounting them via JLCSMT for a 2-board prototype would have added 380.00 CNY (80.34 CAD) in one-time feeder setup fee.

[4] For readers of printed copies who cannot click hyperlinks, you can access LCSC parts via `https://www.lcsc.com/product-detail/{SKU}.html` and Taobao parts via `https://item.taobao.com/item.htm?id={ID}`.

# 5. Build instructions

There are four main steps to build the PowerRAID system: (1) manufacturing the backplane, (2) manufacturing the enclosure panels, (3) flashing the firmware, and (4) assembling the system. The backplane is manufactured by a PCB manufacturer, while the enclosure is manufactured by a laser-cutting service. The assembly of the system is done manually.

## *Manufacturing the backplane*

For the backplane, we recommend using a PCB manufacturing and assembly service that can handle 4-layer boards with soldered copper busbars. In particular, we recommend JLCPCB [22] because our design files are optimized for their manufacturing process.

To manufacture the backplane, the file you need is V2-PCB.zip. You will first submit the Gerber files to the PCB manufacturer, select the manufacturing process options according to `manufacturing_record.md`. Then, select the SMT assembly service, and submit the BOM and pick-and-place files to have the components soldered onto the board. Once you have verified that the manufacturing option matches the record, and that the components are correctly oriented on the SMT preview, you can place the order.

Since some EPS cables may have inverted polarities, please make sure that the SMT preview orientation of the EPS ports matches the orientation of the cable. If unsure, please leave EPS ports out and solder by hand after you have received the cables, backplane, and have verified their polarity with a multimeter.

If you choose to manually solder some components due to high one-time setup costs of low-volume production, a hot-air rework station and soldering hot plate is necessary to solder some components. Please make sure to use a fume hood or proper ventilation to avoid the unhealthy side effects of flux fumes [32], [33]. We highly recommend using the SMT service to solder the copper busbars, QFN IC, and buck ICs because they are difficult to solder manually. The file `JLCSMT_BOM_Record.xls` shows which components were soldered via JLCSMT and which components were soldered by hand in our prototype.

## *Manufacturing the enclosure panels & 3D-printed parts*

The enclosure is manufactured by a laser-cutting service. The files you need are in Enclosure.zip. If you are using an acrylic manufacturer that provide laser-cutting service, you can submit the DXF files directly, specify the thickness, receive a price quote, and place the order.

If you are using a machine workshop like the UWaterloo Rapid Prototyping Center, you need to first order the acrylic sheets (1.5mm 14×11in / 356×279mm, 3.0mm 21×11in / 533×279mm, 4.5mm 26×16in / 660×406mm), bring it to the workshop laser-cutting machine, load the DXF files, specify the thickness on the machining program, and start the cutting process for each board.

For 3D printed parts, you would need to print `PLA Standoff Nut.step` x3, `PLA Standoff Nut Special.step` x1, `Stick Cap.step` x4, `Stick Cap B.step` x4. All of them can be printed with PLA/PETG filament with standard settings without extra support structures. These parts on our prototype were printed on an Elegoo Centauri Carbon 3D printer with a 0.4mm hardened steel nozzle, 0.16mm layer height (0.2mm first layer), 15% rectilinear infill, 2 walls, no support, and using Generic PETG filament at 255°C nozzle / 80°C textured PEI bed temperatures.

## *Flashing the firmware*

First, you should download `esptool` [34] and the pre-compiled release image, `firmware.zip`, which contains the three binaries: `bootloader.bin`, `partitions.bin`, and `firmware.bin`. Then, connect the PowerRAID PCB to your computer using a USB-C cable while holding the onboard BOOT1 button to enter bootloader mode (you can also hold BOOT1, press and release EN1 (reset), then release BOOT1 while the cable is connected). Finally, assuming you are using a Linux PC with no other serial device attached, you can run the following command to flash the firmware:

```
esptool.py --chip esp32s3 -p /dev/ttyACM0 -b 921600 write_flash \
  0x0 bootloader.bin 0x8000 partitions.bin 0x10000 firmware.bin
```

Note that the `/dev/ttyACM0` device path may differ on your system. You can check your path by `dmesg | grep tty` after plugging in the USB-C cable.

Later firmware updates can be performed over WiFi through the HTTP API without shutting down the workstation. If you want to make changes to the firmware, you can follow the instructions in the `firmware/README.md` file for building from source.

## *Assembling the system*

After obtaining all necessary parts and the initial firmware has been flashed, the system can be assembled. The enclosure is designed so that each panel’s tabs seat into another panel’s slot, so the assembly is mostly a sequence of sliding that is easy to assemble and disassemble. 4 M3x6~10 screws and 8 M3x16 screws are needed for the assembly. The step-by-step assembly process is shown below.

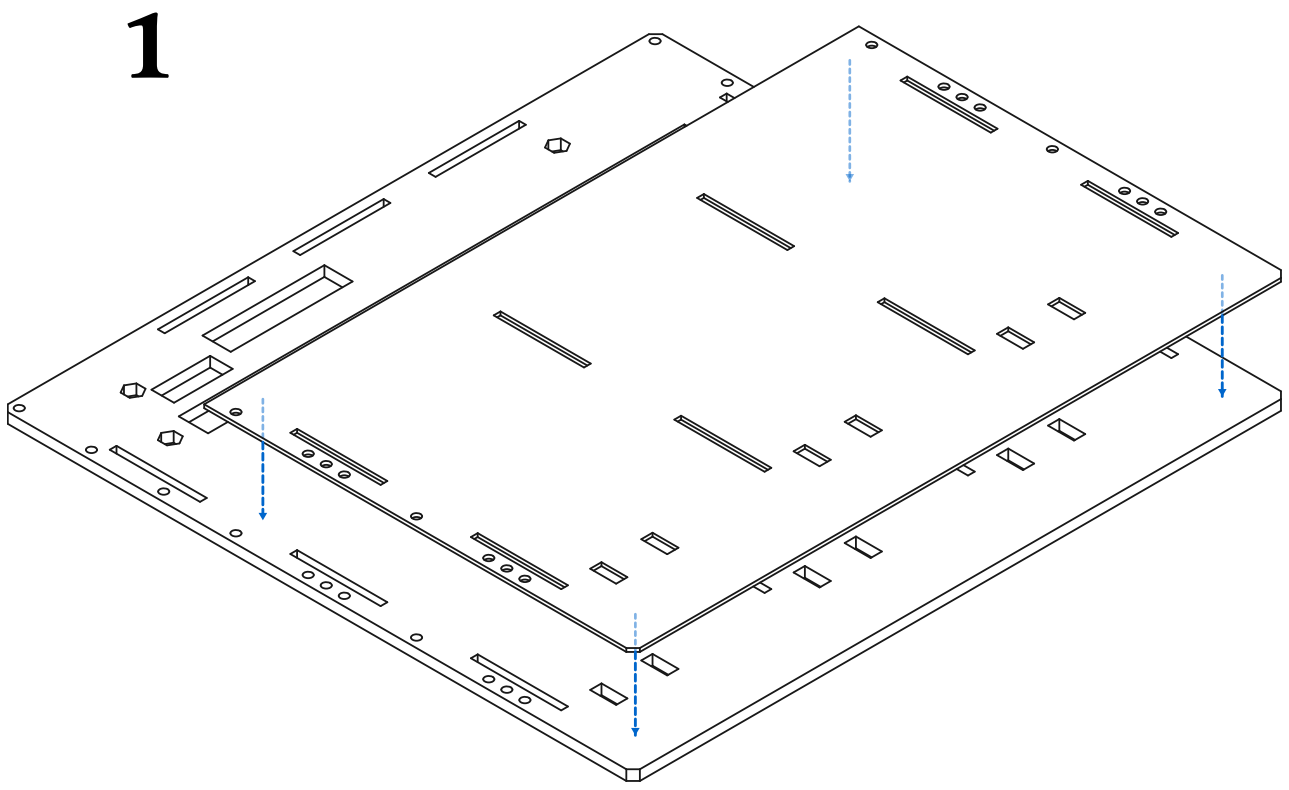

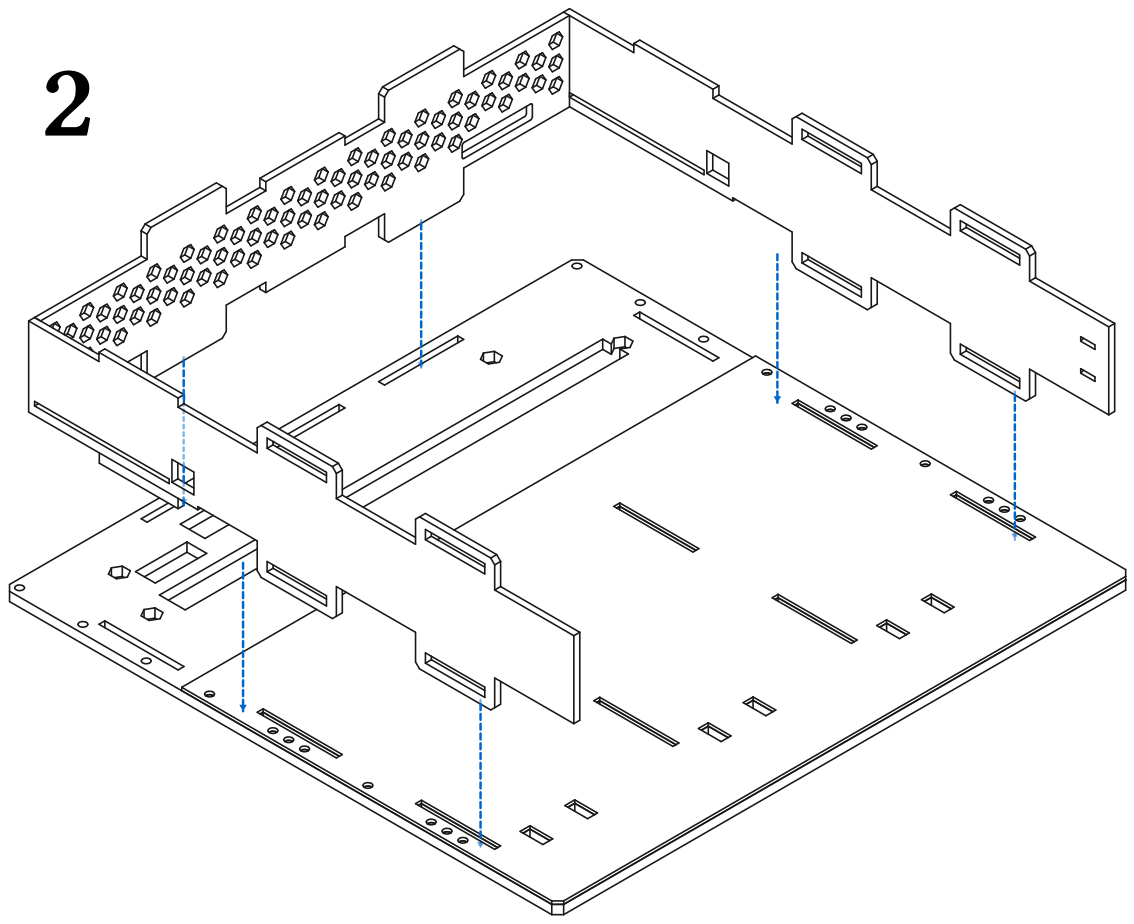

1. **Baseplate and padding:** Overlap the 1.5 mm bottom padding on top of the 4.5 mm baseplate
2. **Walls:** Slide the front panel and the two side walls vertically into the baseplate slots. Note: the two side walls are not the same! One has a cutout for the PSU locking latch. Make sure you place the correct side as shown above!

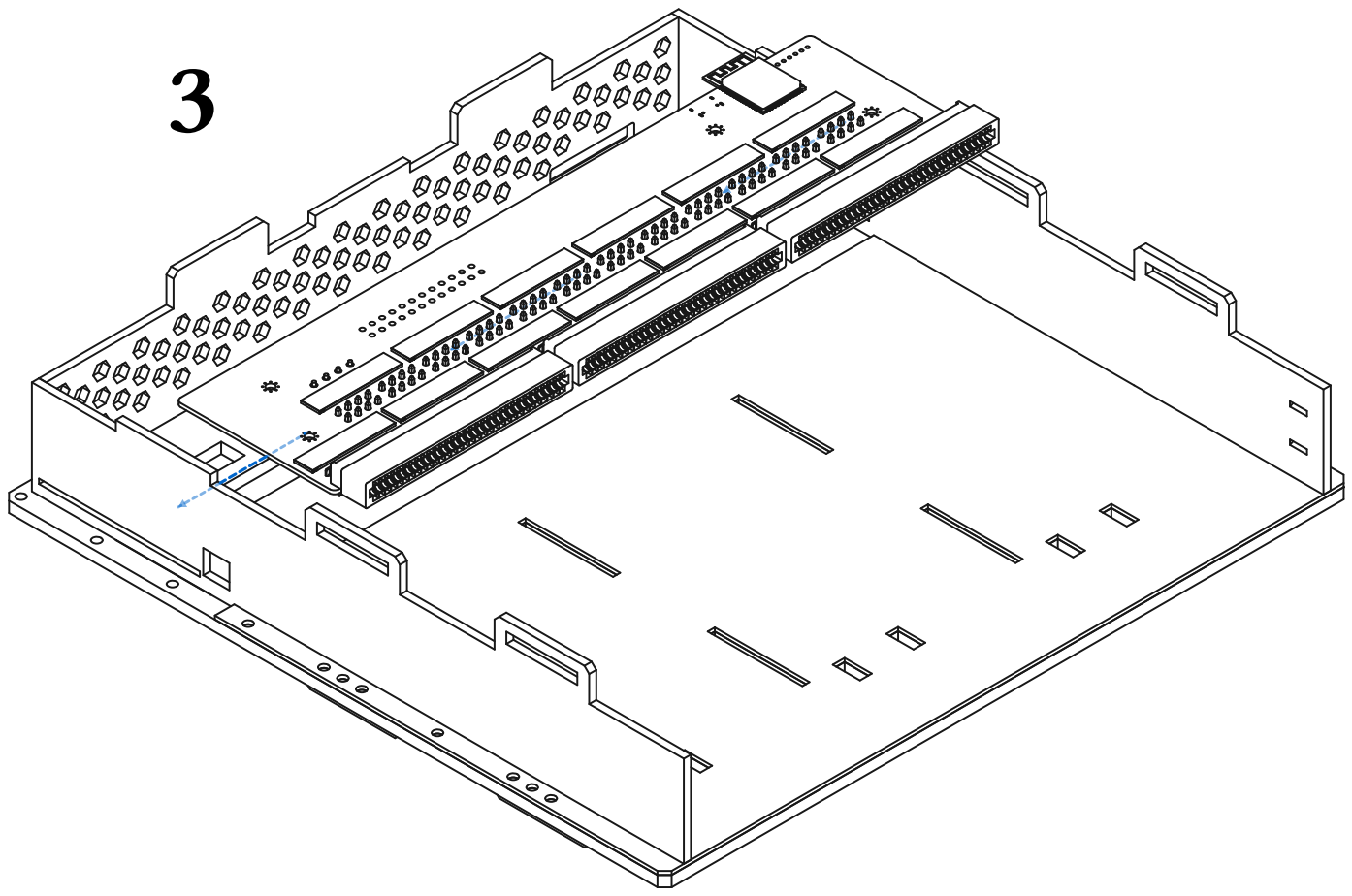

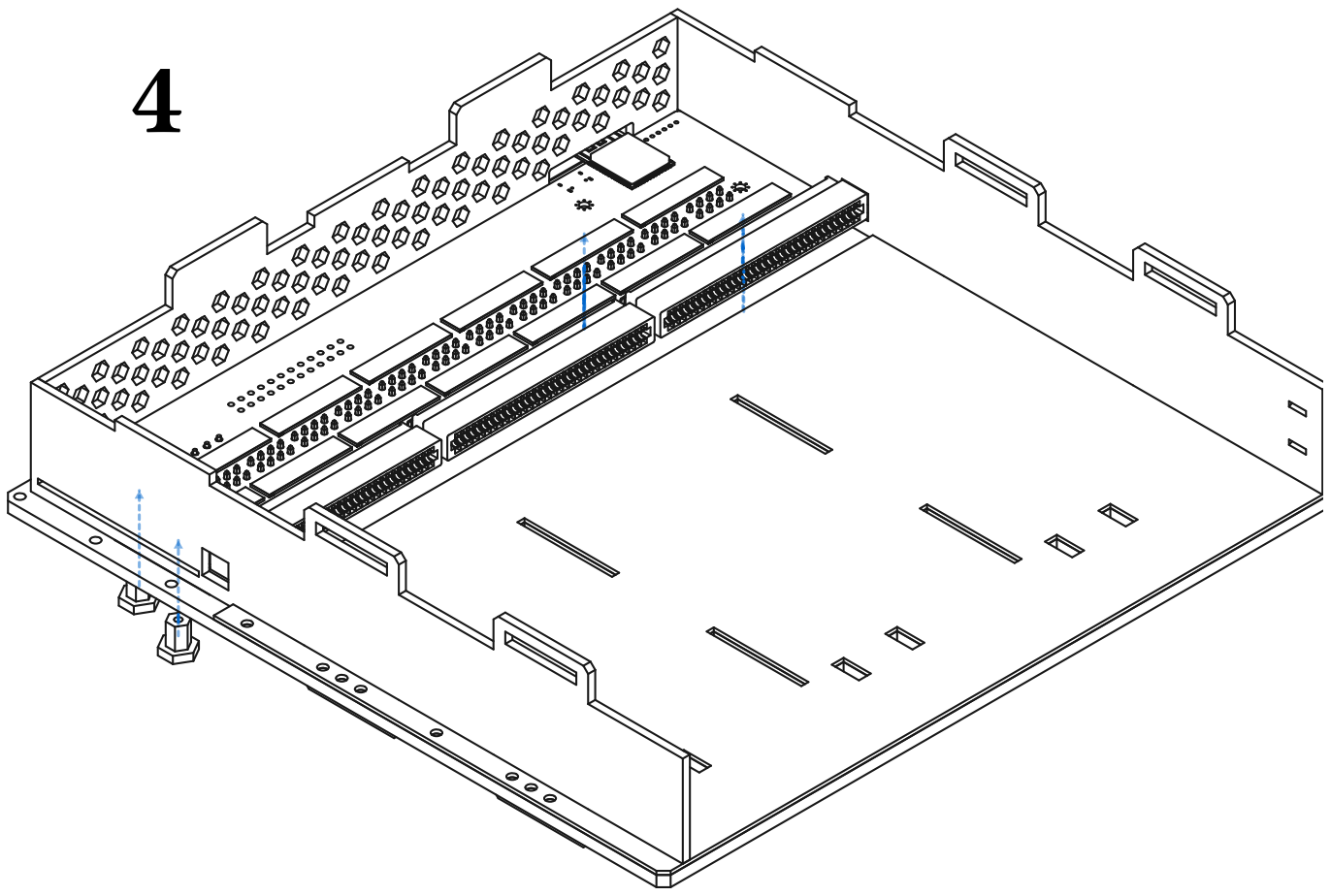

3. **PCB:** Push the PCB in at about 45 degrees angle, you don’t need to align it very well in this step.
4. **Standoff nuts:** Insert a standoff nut from below the baseplate into each of the four hexagonal holes, then screw a M3x6~10 screw from the top of the PCB into the nut. The nuts are hexagonal and sit in matching holes, so the baseplate holds them against rotation. The screws will directly self-tap into 3D-printed PLA/PETG nuts.

**5**

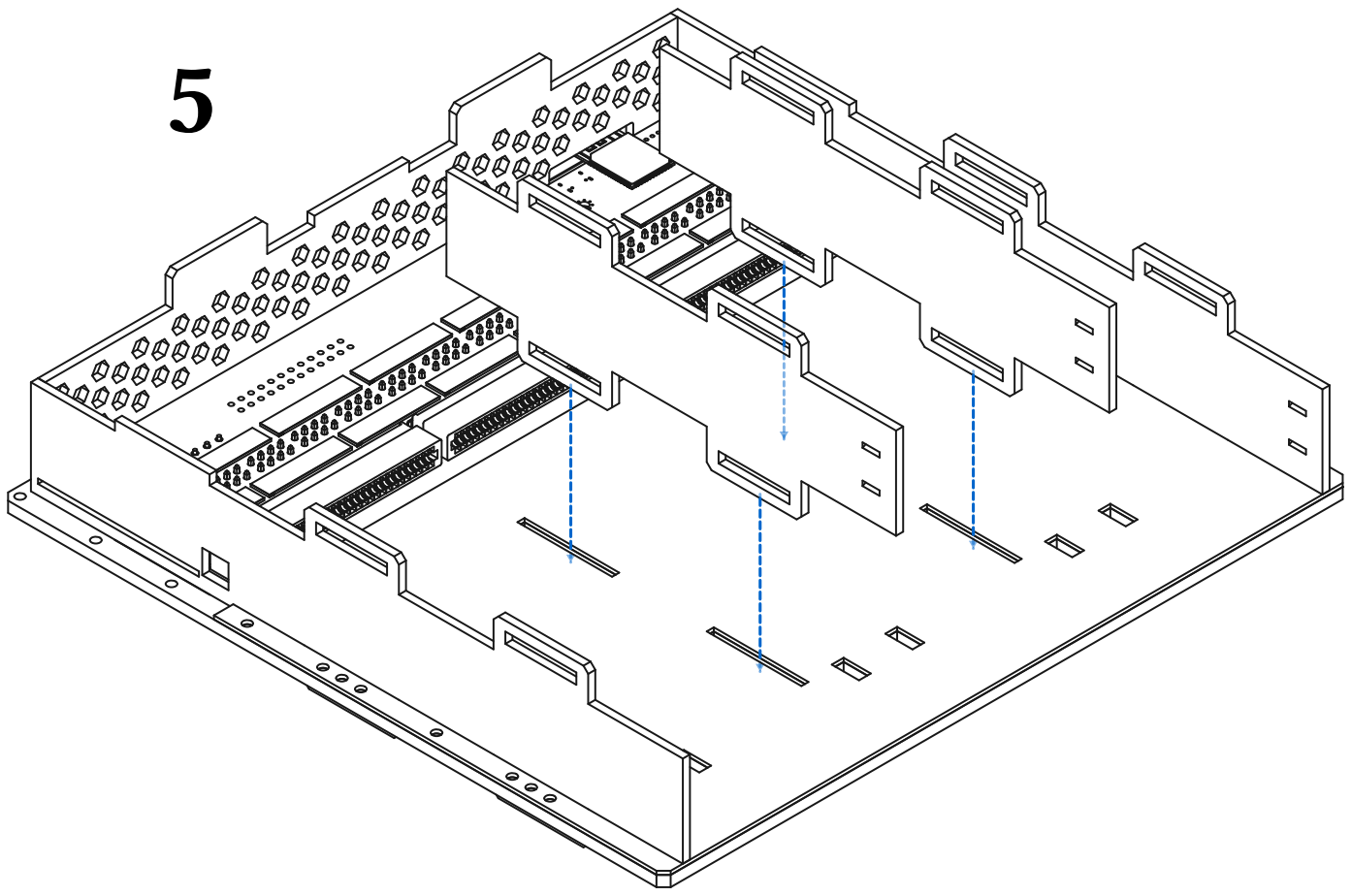

**6**

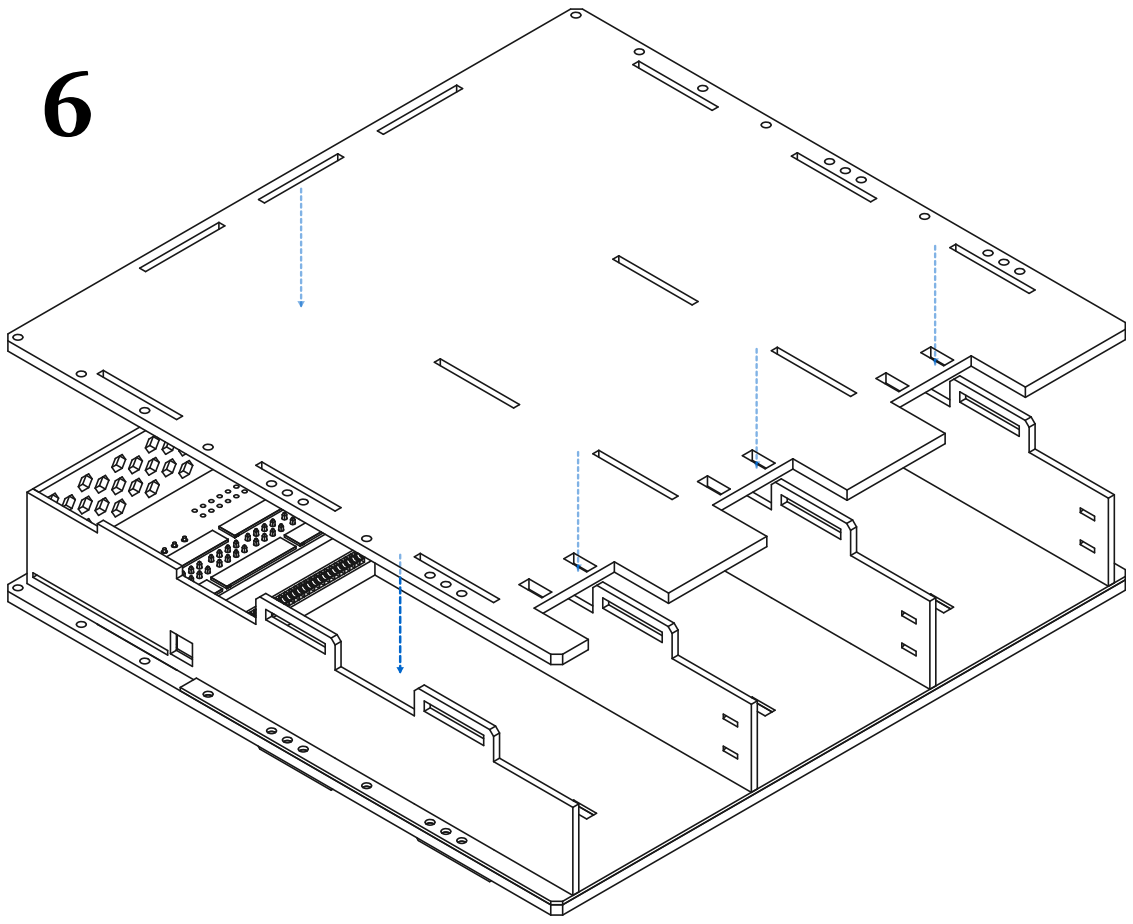

5. **Dividers:** Slide the two dividers vertically into the assembly. Make sure they’re oriented correctly (the latch cutouts should be on the back far from the PCB, and the bottom-side tabs should be longer than the top-side tabs).
6. **Top:** Push the top panel vertically onto the assembly, its cutouts should align with the existing tabs.

**7**

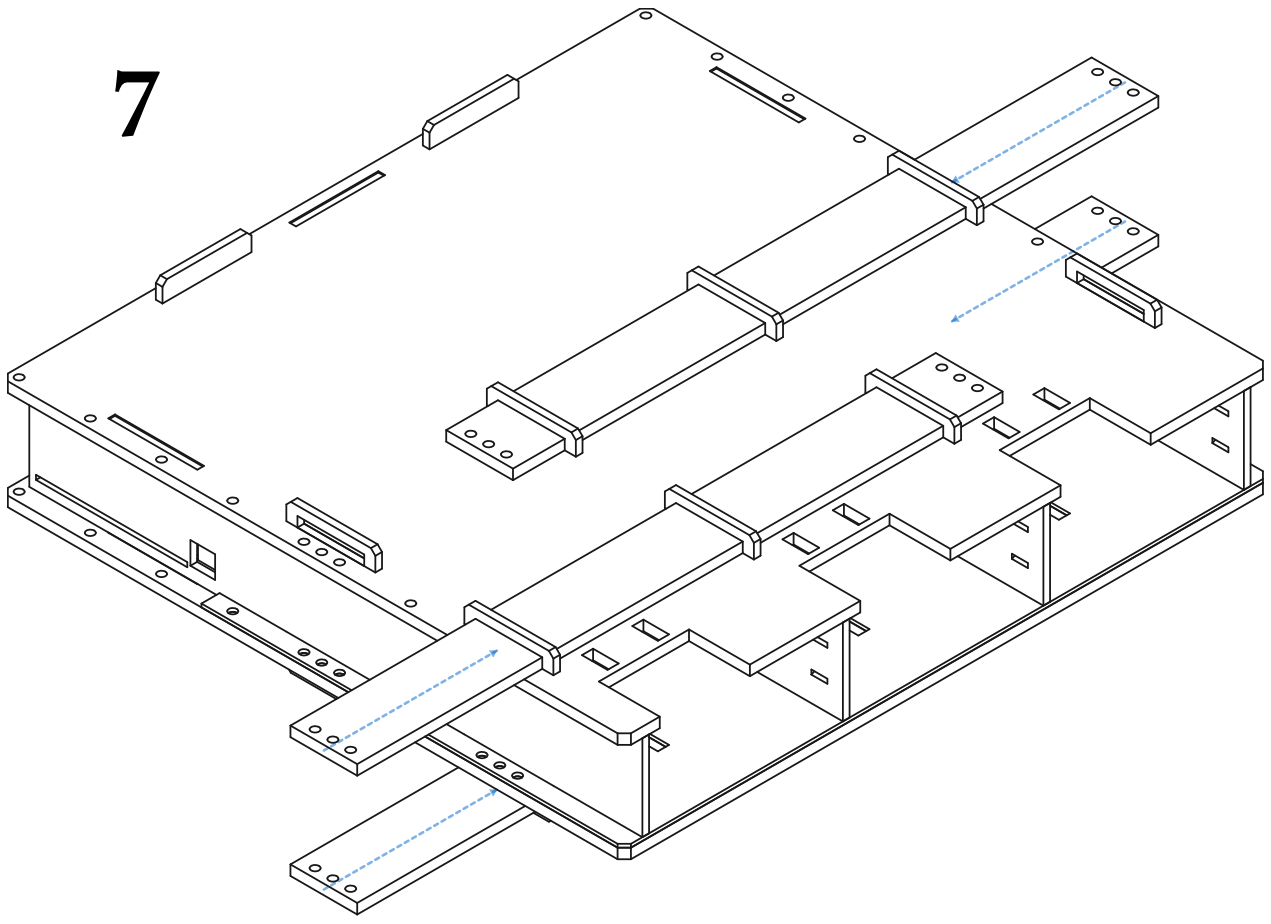

**8**

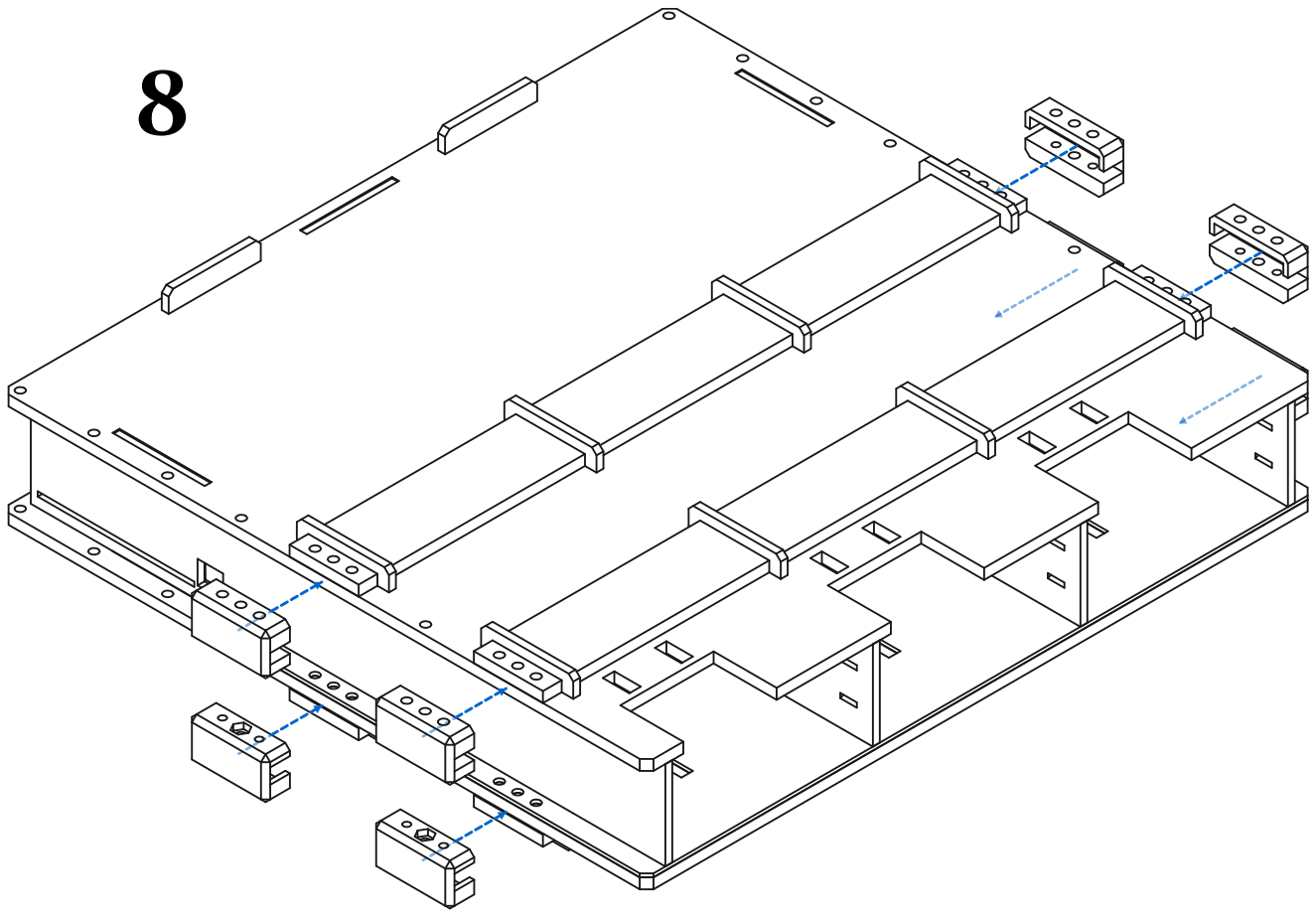

7. **Crossbars:** Slide the four crossbars horizontally through the side walls and dividers on top and bottom of the assembly. They convert passive dividers into structural support beams.
8. **Endcaps:** Slide the eight printed endcaps onto the crossbar ends. Each can be secured either with a single M3 screw tapping directly into the plastic on either side (more convenient for quick assembly/disassembly), or with a screw through the centre into a hexagonal nut (more robust).

**9**

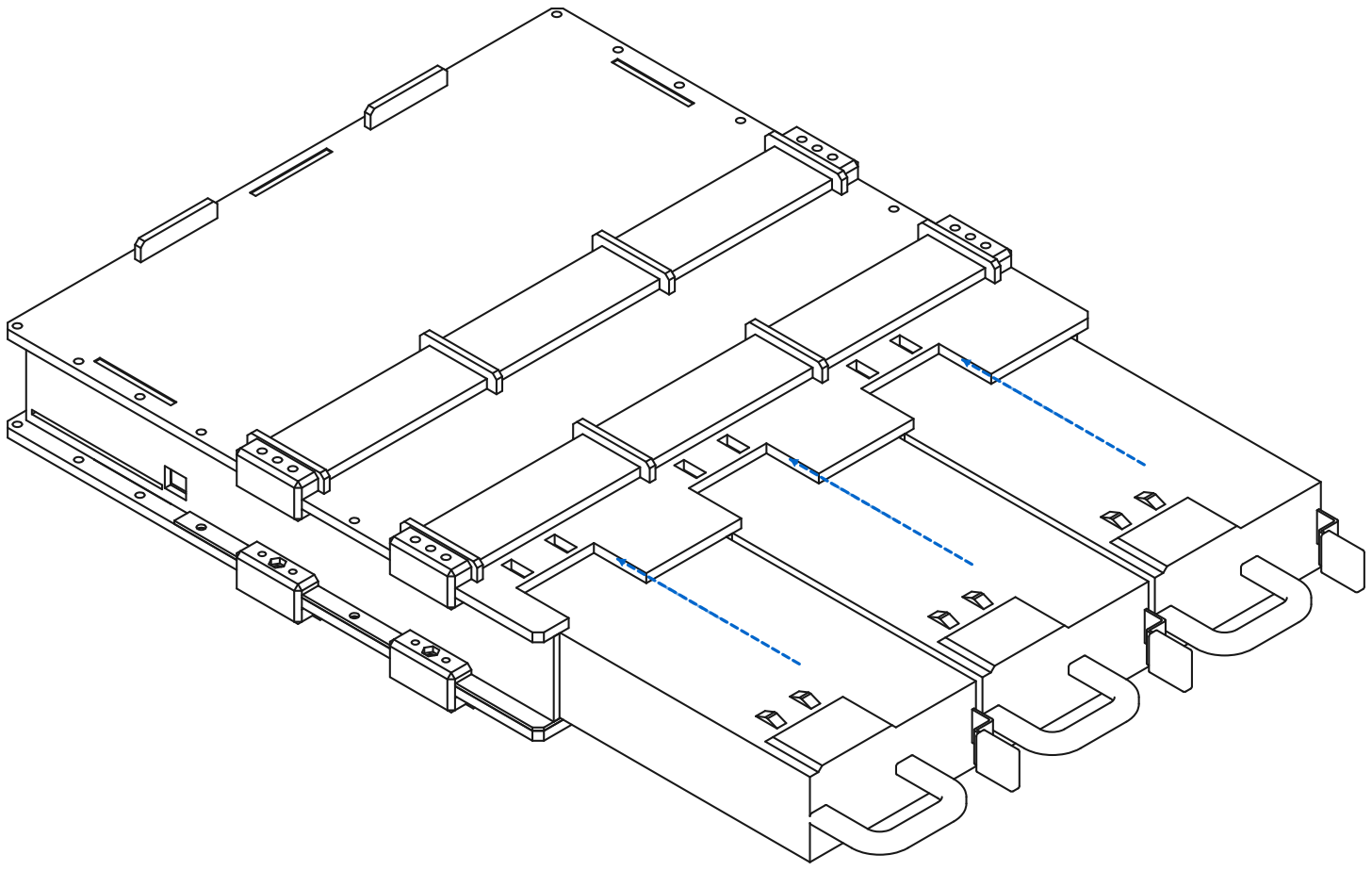

9. **Modules:** Finally, slide the three server modules into their bays from the rear until their card edges seat in the backplane sockets. You may need to use some force and momentum here, as the connectors are designed to be tight.

# 6. Operation instructions

## *Connecting to a WiFi network*

You can connect the PowerRAID system to your WiFi network by plugging in its USB-C to a computer and using a serial console at 115200 baud. A good option is the web-based serial terminal by GoogleChromeLabs [35]. You can use the following serial commands to connect to WiFi and view the LAN IP address:

```
wifi connect "SSID" "password"
wifi status
```

## *Viewing telemetry and Configuring redundancy mode*

After connecting to WiFi, you can view the web dashboard by typing in its LAN IP address in a web browser. The dashboard allows you to view the telemetry of the system, including the voltage, current, and power of each PSU module, as well as the total output. You can also configure the redundancy mode (N, N+1 or N+2), or manually enable/disable and write to the registers of individual PSU modules on this portal. If your local network is insecure, it is also possible and recommended to set a password to protect the web dashboard from unauthorized access.

## *Powering a workstation motherboard*

To connect the PowerRAID system to a workstation, first ensure that all AC cables are disconnected from the PSUs. Then, connect the 24-pin ATX cable to the motherboard, the 8-pin EPS cables to the CPU power connectors, the 8-pin EPS-to-PCIe cables to the graphics/compute accelerator cards, and the Molex cable to any other components that require auxiliary power (e.g., hard drive, fans, etc.).

Before plugging in AC power, please double check that the polarity of the EPS cables is correct. You should logically trace through the 12V and GND sides of the EPS cables with a port pinout diagram. You can also sanity-check using a multimeter, measuring the conductivity (resistance) between the 12V and GND pins on an unused EPS connector (across 12V and GND rows marked on the PCB) while other EPS/ATX/Molex cables are plugged in. If it shows a short circuit, you should investigate and fix the cable and connector polarity before proceeding.

Finally, you can plug in the AC cables to the PSUs and power on the system.

# 7. Validation and characterization

In this section we validate the design described above and characterize its performance. The system has to meet three properties: it must deliver up to 1800W output, it must select the active PSU count that minimizes wall input power at the present load in efficiency mode, and it must survive the loss of one or two modules without interrupting the workstation in redundancy mode.

To validate these properties, we measure the efficiency of each fixed active count across its load range, the behaviour of the automatic active-count policy over an ascending and descending sweep, and the response of the 12V bus to module failures in the N+1, N+2, and no-redundancy configurations.

We then validate thermal behaviour at high load and check the accuracy of the telemetry against independent instruments. All measurements use the resistor load bank and the differential endpoint measurement described below, so efficiency does not rely on the PSU telemetry’s self-reporting accuracy.

The lab-bench validation experiments were conducted in an open-frame environment (without the enclosure) to support direct wiring, differential voltage taps, and thermal spot measurements.

Finally, we wire the full PowerRAID system inside the enclosure to a real-world workstation PC to verify that it can reliably power the system, and preserve the previously established lab-bench properties under real-world conditions.

## *Lab-bench Evaluation setup*

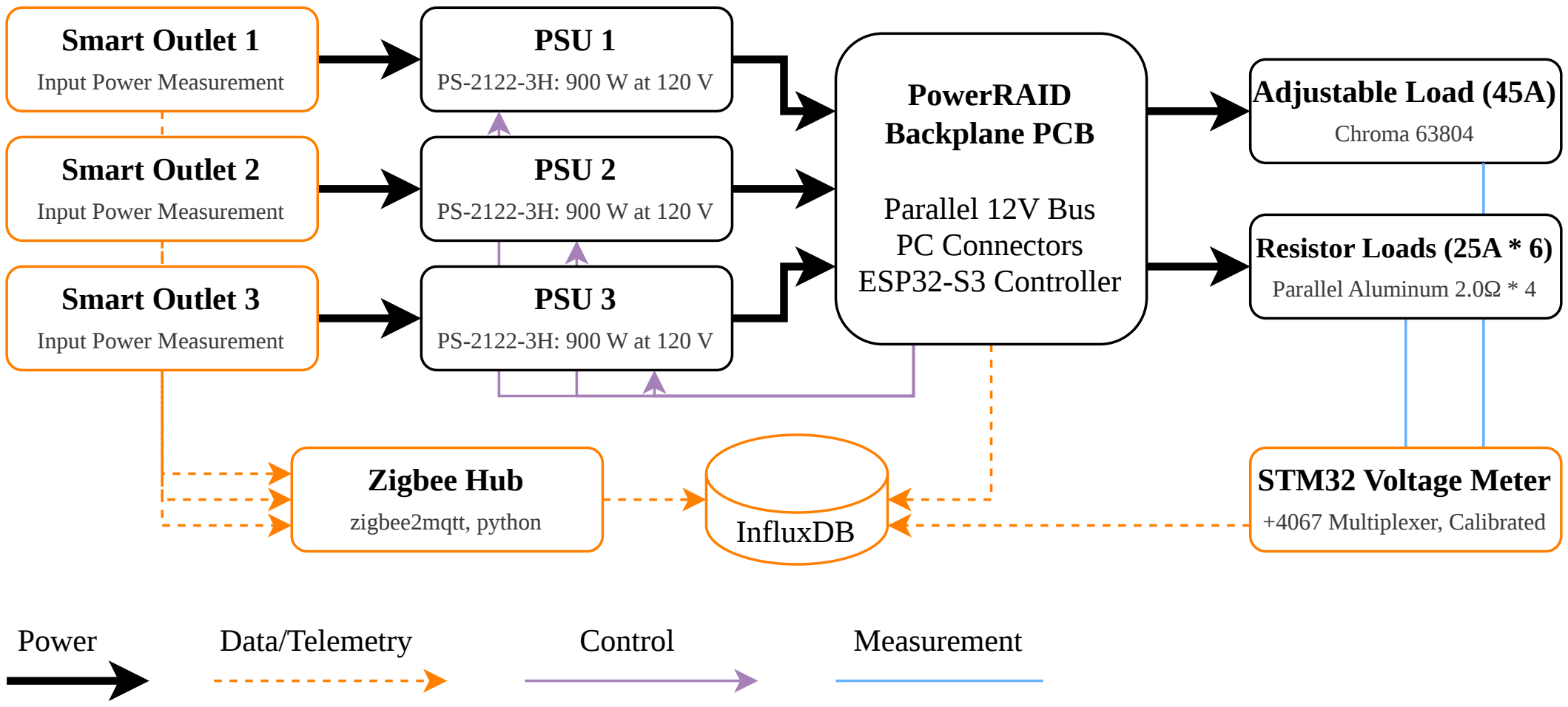

Figure 7: Architecture diagram showing the power backplane, server PSUs, loads, and measurement equipment.

As shown in Figure 7, the PowerRAID system consists of 3 PSUs connected to the backplane PCB as detailed in Section 2. For evaluation, the 12V output of the backplane is connected to the loads, consisting of a resistor load bank and a Chroma programmable load. The resistor load bank is specially designed for this system due to its low-voltage high-current nature. In practice, the load would be a workstation with a motherboard, CPU, GPUs, and other components.

The components on Figure 7 shown in orange are for measurement and validation purposes only, outside of the intended real-world use. These include the 3 Zigbee smart outlets that measure the AC power draw of each PSU, the InfluxDB that aggregates and stores the time-series data, the Zigbee hub that collects the data from the outlets forwarding them to InfluxDB, and the calibrated STM32 voltage meter with a 4067 multiplexer that measures the 12V voltage drop using a differential method from each of the 14 endpoints (VCC and GND) of the load.

## *Loads*

Due to the low-voltage (12V) and high-current (150A) nature, no commercial programmable load can cover our designed capacity. The lab provided a very capable Chroma 63804 programmable load, but it is limited to 45A (540W) at 12V.

To reach the full 1800W capacity, we designed a custom load using heat-resistant aluminum resistors, high-current manual switches, and an aluminum heat sink.

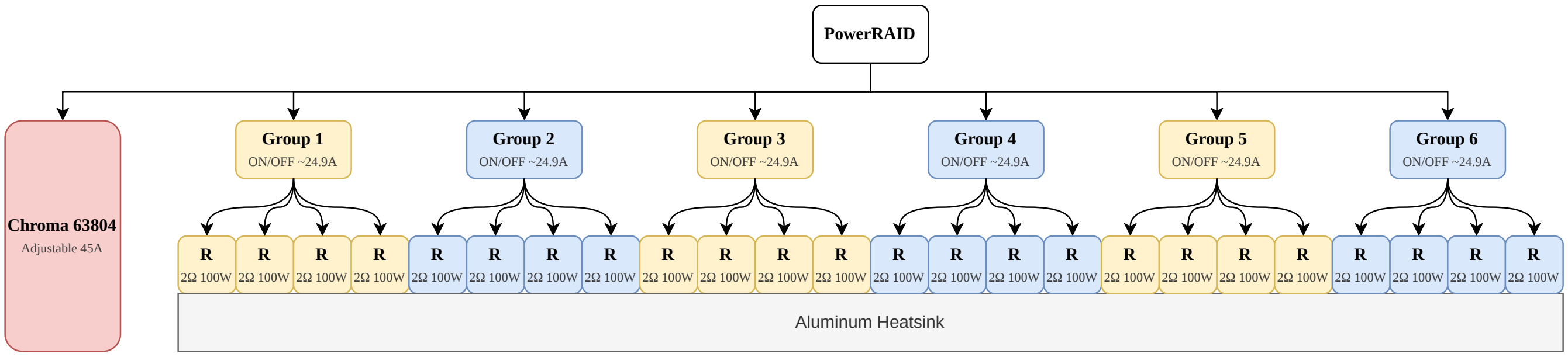

Figure 8: Load setup diagram

As shown in Figure 8, the load consists of 24 resistors total in 6 groups. Each resistor is 2Ω and rated for 100W. Each group contains 4 resistors in parallel, which combines to 0.5Ω per group, rated at 400W total. At a nominal 12.4V, each group is calculated to draw 24.8A of current, and dissipate 307.5W of power as heat, which is under the 400W rating.

In practice, the bus voltage drooped to approximately 12.0V at resistor terminals under load, and the measured per-group current was 24.9A. This corresponds to an effective resistance of 0.482Ω. The small difference from the nominal 0.5Ω calculation might be caused by contact resistance and the temperature coefficient of resistors under load.

We used 6 groups of 4 resistors instead of 6 single resistors because a single 0.5Ω resistor rated at 400W is 5.3x more expensive than the sum of 4x 2Ω resistors rated at 100W.

Each group is connected to a 30A-rated manual switch, which allows each group to be controlled independently to adjust the total load. When all groups are active, the total load is calculated to be 1845W. In practice, the actual load may be less than the calculated value due to high-current voltage drop and resistance changes under heat. The 6 groups are mounted on a large aluminum heat sink with screw holes drilled and tapped in the E5 Engineering Student Machine Shop. We used a portable floor fan to provide forced airflow across the setup during operation and testing, though exact airflow rate was not measured.

To allow for fine control of the load power, we also connected the Chroma programmable load in constant-current mode, in parallel with the 6 resistor groups.

This design, combined with the existing Chroma programmable load, allows us to test the system at any load from 0W to a theoretical maximum of 2385W (under ideal conditions with no voltage drop), which is enough to cover the full range of our 1800W testing needs.

### *Differential endpoint voltage measurement*

Due to the high-current nature of the setup, voltage drop is a significant factor that can make ideal calculations inaccurate. To accurately measure the voltage drop and therefore the actual power delivered to each load group, we designed a 7-channel differential voltage measurement system using a STM32 microcontroller and a CD4067 multiplexer.

The differential measurement is done by measuring the voltage at the load positive and load return terminals separately compared to a common reference ground on the PSU side (not at the load terminals). For example, if the actual voltage is 12.4V at the PSU but 12.0V at load terminal, the positive end might measure 12.2V and the return end might measure 0.2V, which gives a differential voltage of 12.0V. We used this differential measurement method instead of a direct load-terminal measurement because the STM32F103 ADC operates on shared ground, so it is impossible to have different ground references for each load terminal channel when multiple channels are needed.

Since the ADC can only measure up to 3.3V, we used a resistor voltage divider (47kΩ / 10kΩ) to scale down the 12V load positives. The load negatives were not scaled down because they are always <3.3V. For safety, we added a 10kΩ series resistor in front of every CD4067 input pin and between the CD4067 output and the STM32 ADC input pin. Figure 9 shows the detailed wiring of the measurement circuit.

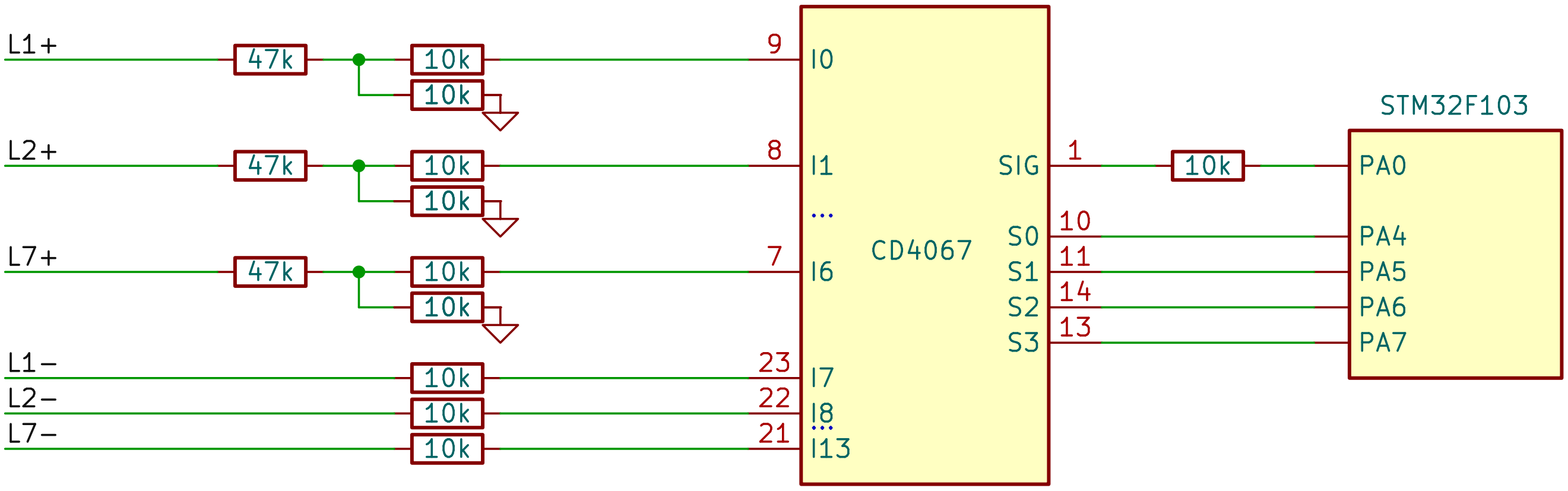

Figure 9: Wiring of the differential voltage-measurement circuit (duplicate items and irrelevant pins are abbreviated).

Since the resistors used in the voltage divider have a 1% tolerance, calibration is needed to ensure accurate readings. To compute the calibration offsets, we connected a 12.00V lab power supply to each of the 7 voltage-divider measurement points, verified the 12.00V reading with a Fluke multimeter, recorded the ADC reading, set the power supply to 0V, recorded the ADC reading again. The calibration offsets are then hard-coded into the measurement firmware, which sends the measurements over USB serial to a linux laptop that records the data into InfluxDB.

### *Measurement procedure*

All experiments are conducted using the same procedure. Before the experiment, we create a CSV test plan that specifies the target power for each step, which determines which load groups to turn on and the Chroma load current setting. Since the resistor group switches are non-automated, the experiments are mostly manual with some help from a python script. The script reads the CSV file and displays the next action (e.g., “turn on resistor group 2 and set Chroma to 10A”) to the operator, who will apply the action, watch the live readings stabilize on InfluxDB, and press enter. During each round, the script records to InfluxDB a start marker, target power, expected load configuration, and an end marker 30 seconds later.

The script does not record or access the data, it only records the start and end markers to InfluxDB. The data is later extracted from InfluxDB using a separate script that computes average readings between the start and end markers, and outputs a CSV file with the average readings for each step. The extracted CSV file is then used for analysis and plotting.

During extraction, we compute delivered output power as:

$$P_{\text{load}} = \sum_i V_{\text{measured,i}} \times I_i \tag{1}$$

For the Chroma load, I is the current target set on the load that the script recorded. For the resistor groups, we used a constant 24.9A per-group current, which is the actual current measured flowing through the wires. Reported efficiency is calculated as:

$$\eta = \frac{P_{\text{load}}}{P_{\text{in}}} \times 100\% \tag{2}$$

where $P_{\text{in}}$ is the sum of the wall AC power measured by the Zigbee smart outlets. We used this metric for efficiency because it accounts for all loss within the system, and simply compares the amount of heat generated against the amount of energy consumed.

### ***Fixed-count efficiency***

To obtain the baseline efficiency curves for the firmware efficiency optimization, we forced a fixed active count (1, 2, and 3 active), and swept through 0~100% load of each configuration. For 1 and 2 PSU configurations, each sweep measures at 12 load checkpoints (0%, 5%, 10%, 20%, …, 100%). For the 3-PSU configuration, the sweep includes 10 checkpoints, ending at 85% or 2295W, which is the highest achievable load in our testing setup. Data points above 1800W are only for demonstration, and are outside the intended operating range of the system.

Throughout each fixed-count run, all 3 PSUs remain installed and AC-connected, and only the intended number of PSUs are enabled via the `PSON#` signal. The measured input power includes the standby draw of the disabled modules, which are treated as losses of the system. This is because a real operating PowerRAID system will also observe the standby power draw as a loss. The standby draw of an inactive PSU is measured to be 3.0~4.3W.

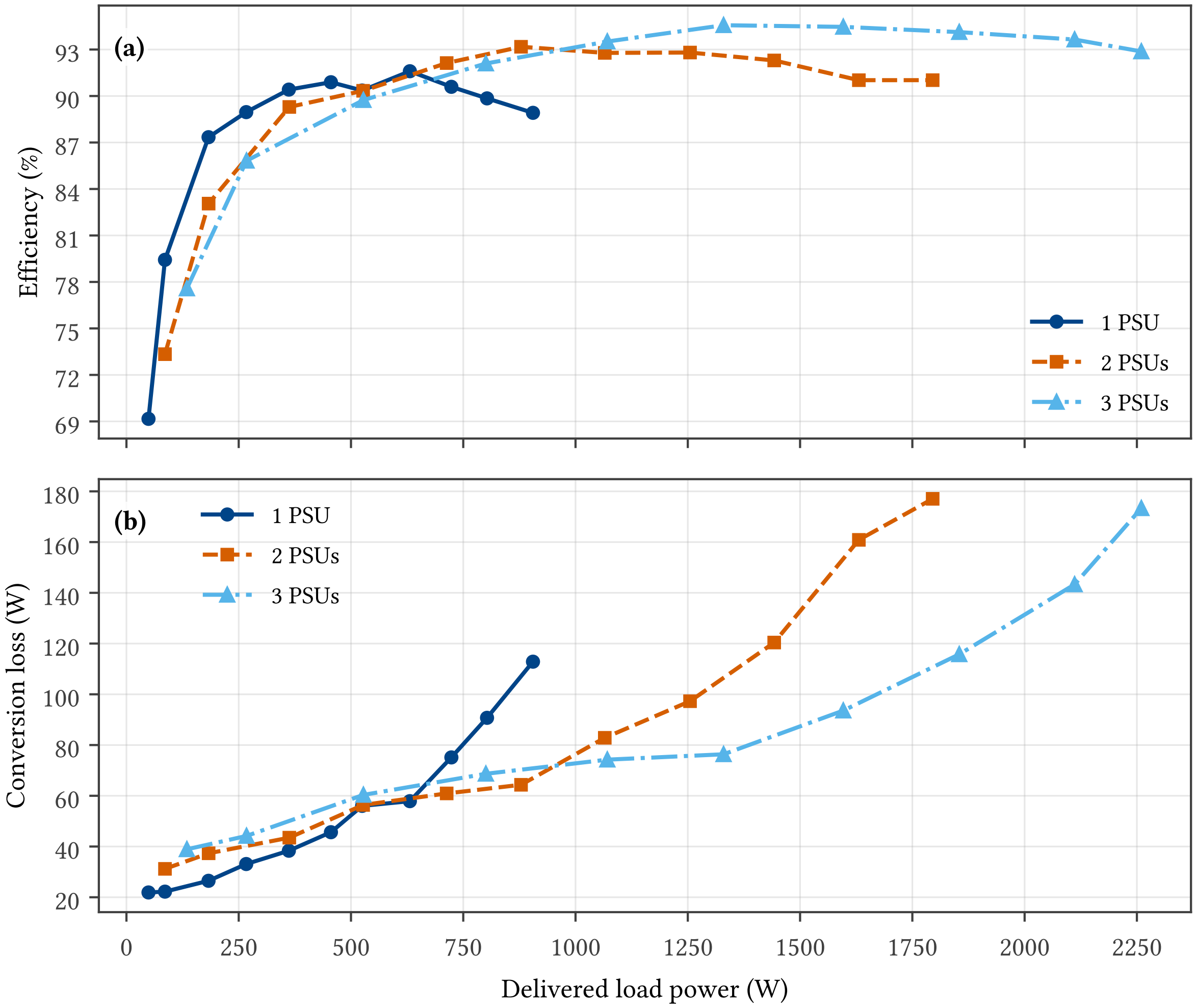

Figure 10: (a) Measured load-terminal efficiency and (b) conversion loss for 1~3 active PSUs, swept over 0~100% load.

As shown in Figure 10, the system’s efficiency depends heavily on both load and active count. A single active PSU reaches its best efficiency near medium-load and is inefficient at low load or near its rating. The two- and three-PSU configurations shift the efficient region to a higher output power, but still retain the same general trend of decreasing efficiency at high and low ends.

The measured load-terminal efficiency ranges from ~69% minimum to ~94.6% maximum. The wall-input efficiency curves for the three configurations intersect at 637.6W (1 vs 2 PSUs) and 954.3W (2 vs 3 PSUs), so the most efficient fixed configuration is one PSU below 637.6W, two PSUs between 637.6W and 954.3W, and three PSUs above 954.3W. The firmware policy uses these crossover points to determine the most efficient configuration at any given load.

### *Automatic active-count selection*

After measuring the baseline efficiency curves of all 3 active-counts, the crossover points are programmed into the firmware as the profile for the automatic active-count selection policy.

We then enabled automatic active-count (efficiency mode) with the redundancy requirement set to 0, and executed a measurement plan that sweeps through 18 checkpoints, including an initial idle checkpoint, an ascending sweep, and a descending sweep. Additional checkpoints are included at the predicted switching thresholds at 637.6W between 1 and 2 PSUs, and 954.3W between 2 and 3 PSUs, in both directions.

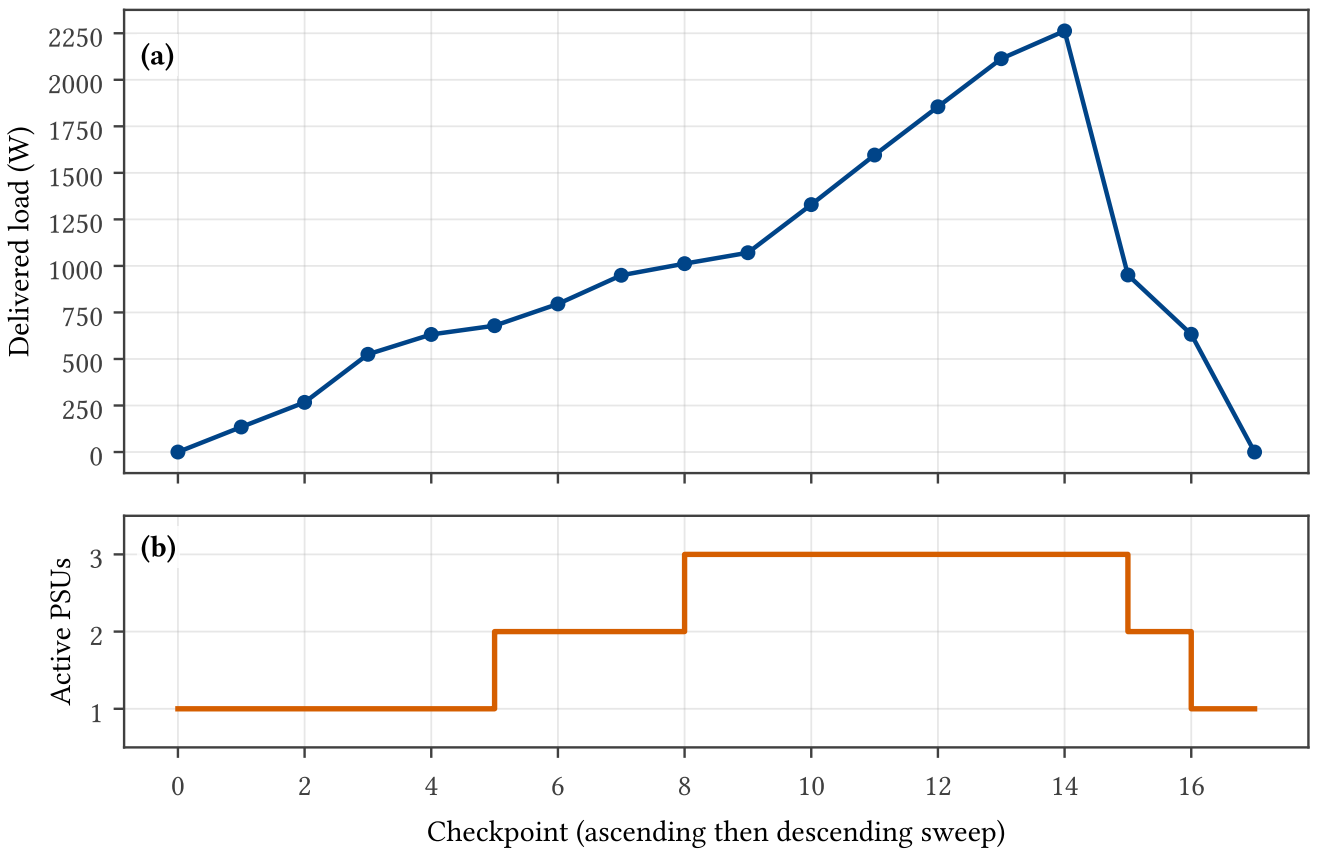

Figure 11: (a) Delivered load power and (b) active PSU count over the ascending and descending sweep.

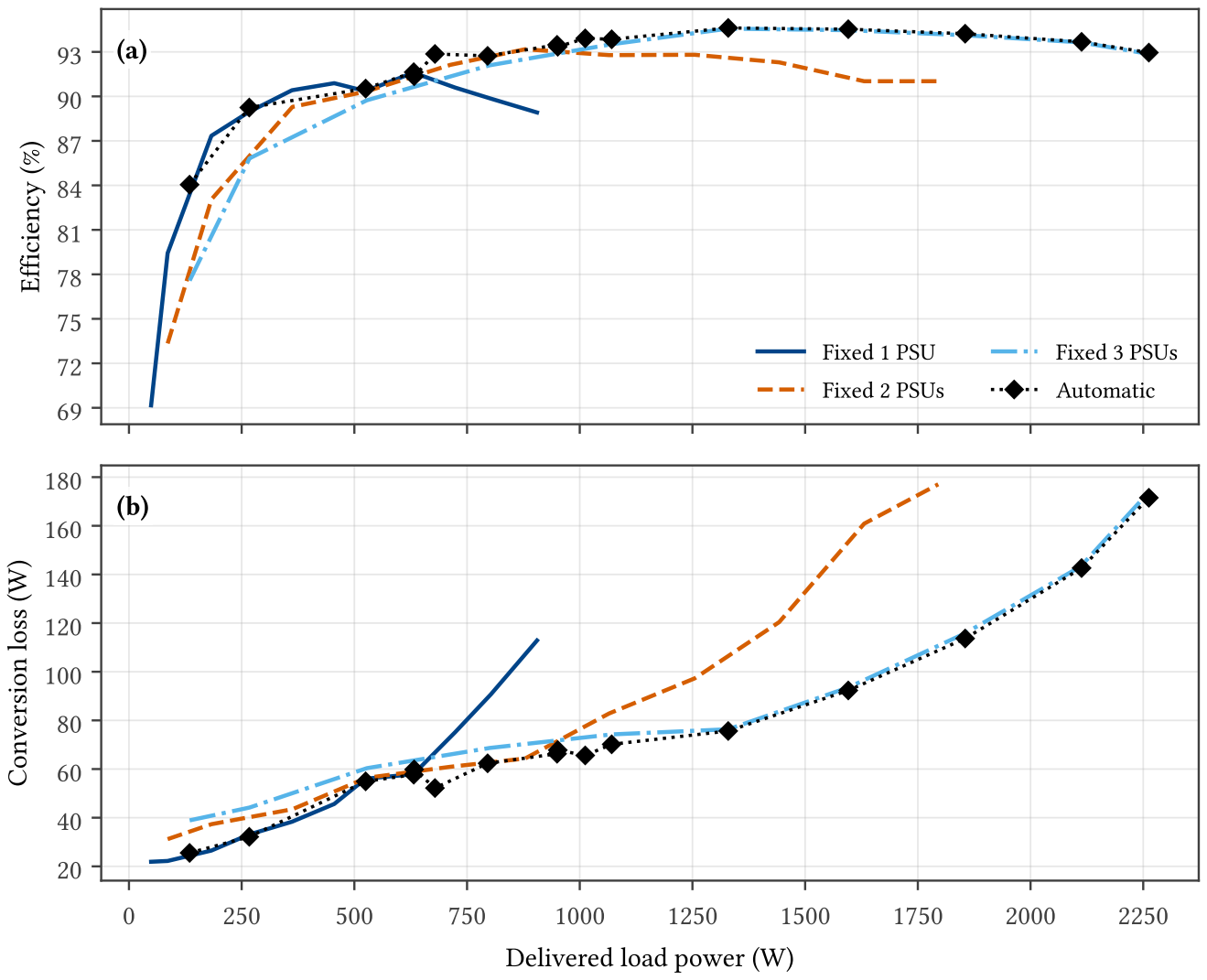

Figure 12: (a) Policy efficiency and (b) conversion loss against the three fixed counts.

In this experiment, the controller completed the full 1 -> 2 -> 3 -> 2 -> 1 sequence over the ascending and descending sweep, as shown in Figure 11. Every recorded window had a stable active count that matched the requested count. At every checkpoint, the controller selected the active count with the highest efficiency from the fixed-count curves, matching the empirical optimum shown in Figure 12. The transitions occurred near the predicted crossovers: the 1->2 transition fell between 632W and 679W delivered load, and the 2->3 transition fell between 950W and 1012W.

### *Redundancy and fault response*

We simulated module failures by disconnecting the AC input of active modules using the smart outlets while the system is under load. Because the backplane uses active redundancy (droop sharing) in the redundant configuration, a module failure should be absorbed by the survivors without any output interruption. Therefore, this experiment validates whether the 12V bus at the load terminals stays in regulation throughout an AC-disconnection fault.

**N+1, one fault at high load:** With one spare module configured, the system capacity is 1800W. We loaded the system to ~1680W with all three modules active, and disconnected the AC input of one module to simulate failure. Figure 13 shows the two survivors taking over immediately: the bus fell from 12.1V to a minimum of 11.93V, a 1.6% dip that stayed inside the ATX –5% limit, and the load was not interrupted.

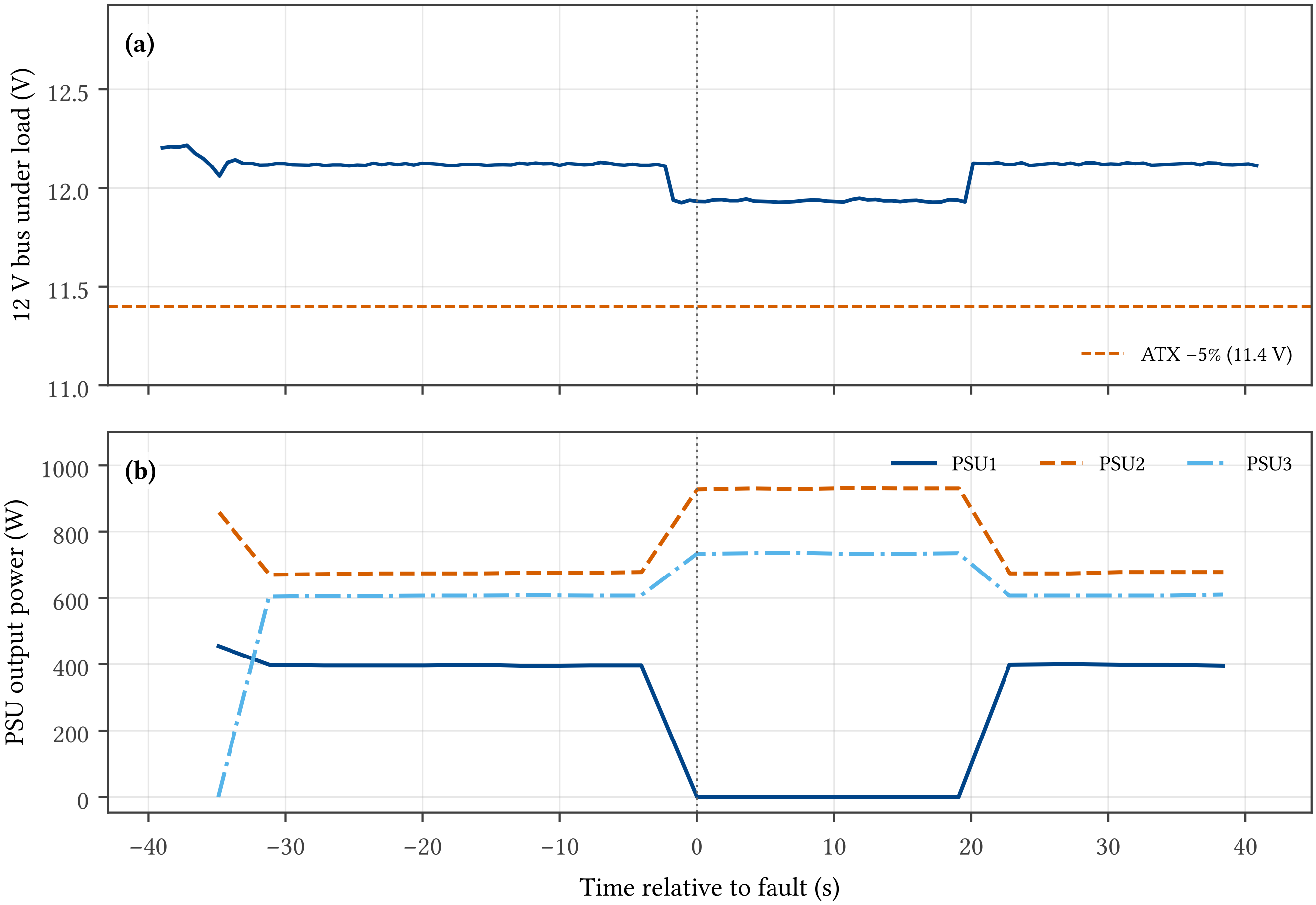

Figure 13: N+1 redundancy test: (a) 12V bus at the load terminals and (b) per-module output power around the disconnection of one active module at t = 0.

**N+2, two faults, sequential and simultaneous:** With two spares configured, the system capacity is 900W. We loaded the system to ~860W and disconnected the AC inputs from two modules. In the sequential fault test, the two modules were disconnected ~35s apart (Figure 14). In the simultaneous fault test, the two modules were disconnected at the same time (Figure 15). A single module carried the full load in both cases, and the bus stayed within the ATX −5% limit.

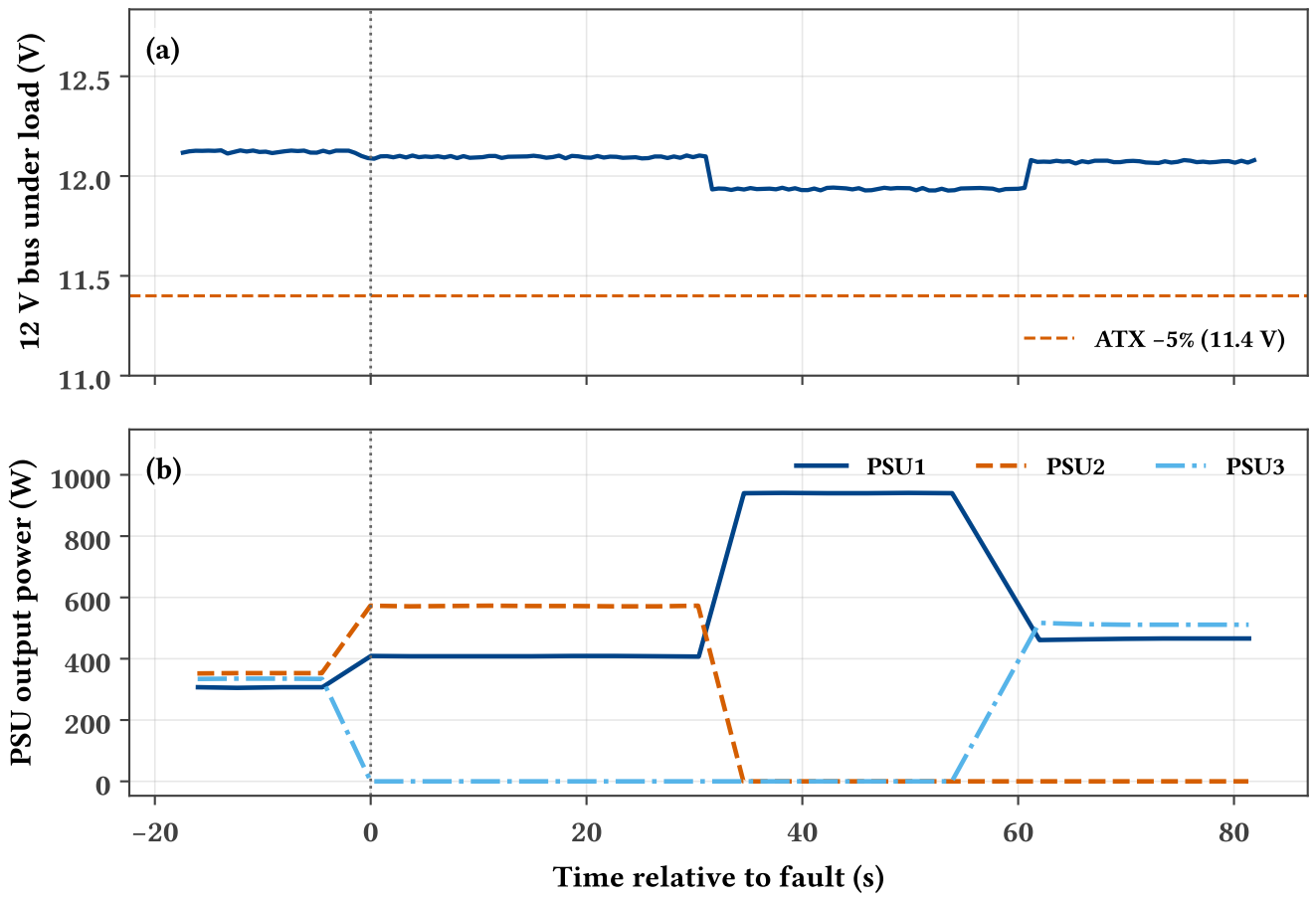

Figure 14: N+2 redundancy, 2 failures in sequence: (a) 12V bus voltage and (b) per-module output power.

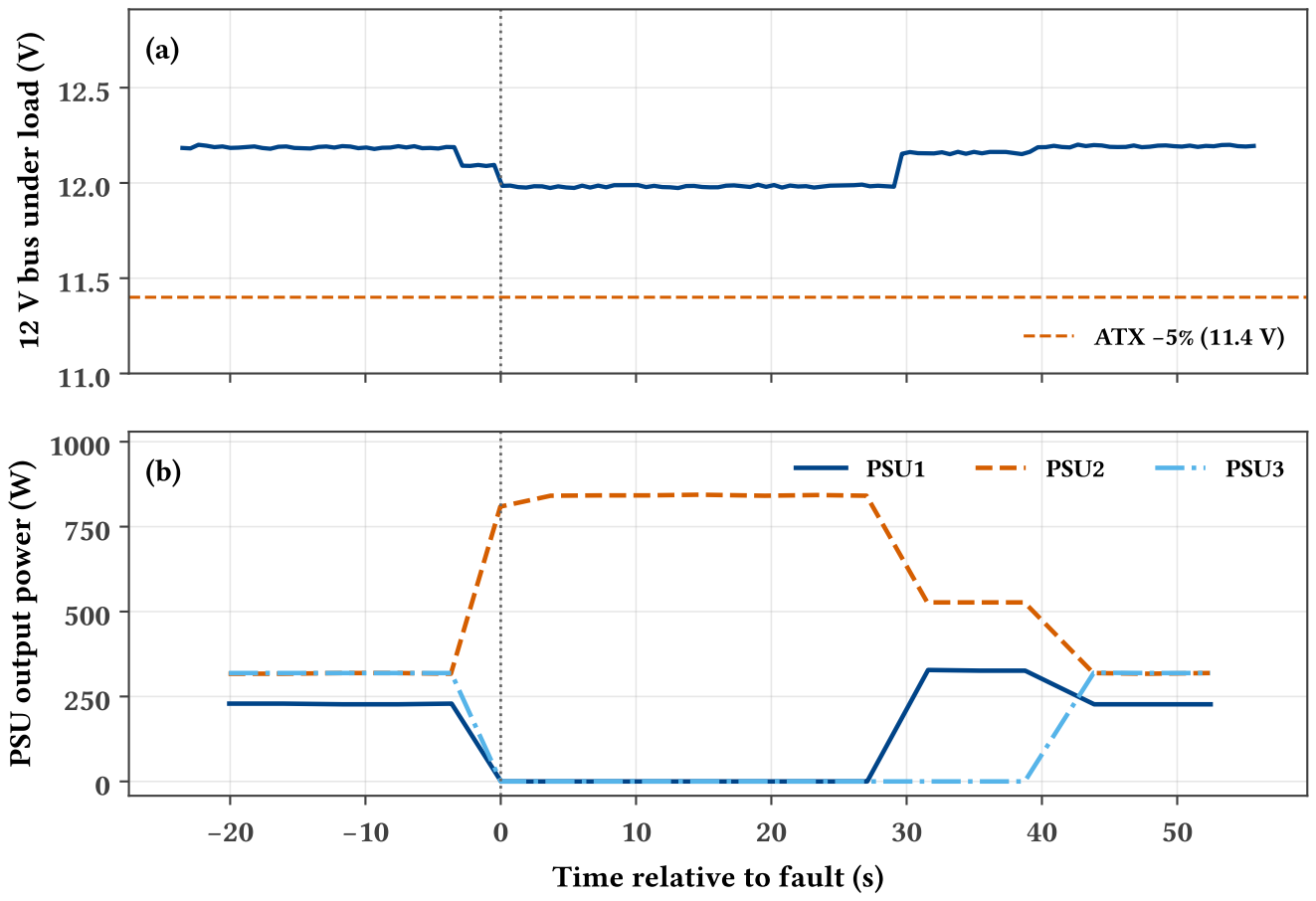

Figure 15: N+2 redundancy, 2 failures simultaneously: (a) 12V bus voltage and (b) per-module output power.

**N+0, failure recovery:** In N+0 (no active redundancy) mode, the system cannot keep the output alive over a failure because there are cases when only one PSU is active (selected by the auto active-count policy for maximum efficiency).

However, even though the system cannot ride through a failure, it can recover from failures by restarting after the output has shut down.

At ~290W with zero redundancy, the auto active-count policy holds exactly one module active. Removing its AC input takes away all output capacity, so the bus voltage collapses. The controller detects the loss and enables a survivor, restoring 12V within 1-2s (Figure 16). The controller itself stayed powered from the standby rail of the surviving modules throughout the fault. Disconnecting the AC input of the second module about 25s later produced the same recovery pattern.

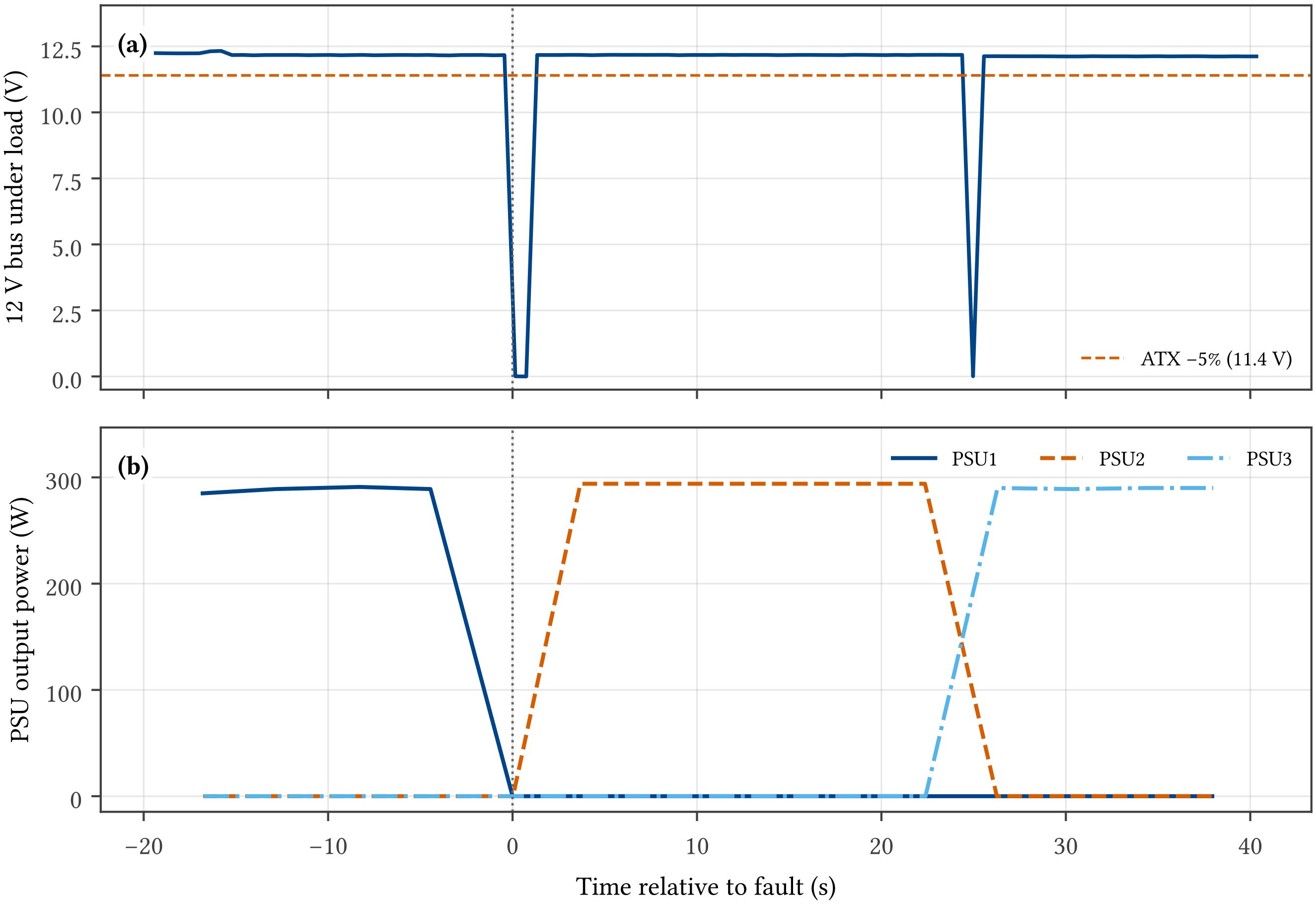

Figure 16: Recovery in no-redundancy mode at ~290W: (a) 12V bus voltage and (b) per-module output power. The sole active module is disconnected at $t = 0$, collapsing the 12V bus; the controller enables a survivor and restores output.

One failure case is worth noting here because it does not actually fail. If the load is below the 954.3W two-to-three crossover (two PSU modules are active), losing one module does not actually produce a failure. This is because a single module can briefly carry the 950W spike from the loss, carrying the full load without tripping its protection, which leaves the controller enough time to enable a survivor with no output interruption at all. This case therefore behaves like the N+1 test rather than recovery, and this is why the recovery path is only applicable at low loads.

### *High-load thermal behaviour*

During the 13-minute high-load stress test (Figure 17), the PSU internal temperatures rose from ambient to ~76°C during the ramp, then decreased as the internal fans increased speed to compensate. The PSU modules remained within their normal operating temperature range, and we recorded a peak of 1846W at the AC input. Spot measurements with a handheld infrared thermometer showed that the PCB remained between 30.7°C and 34.8°C at the end of the test.

This test was stopped at around 13 minutes due to thermal limits on the resistor load bank, which was not designed for sustained operation at high power. The load reached ~190°C at the 13-minute point, which is above its safe operating temperature. The PowerRAID solution and PSU modules remained within their normal operating range and were not the limiting factor.

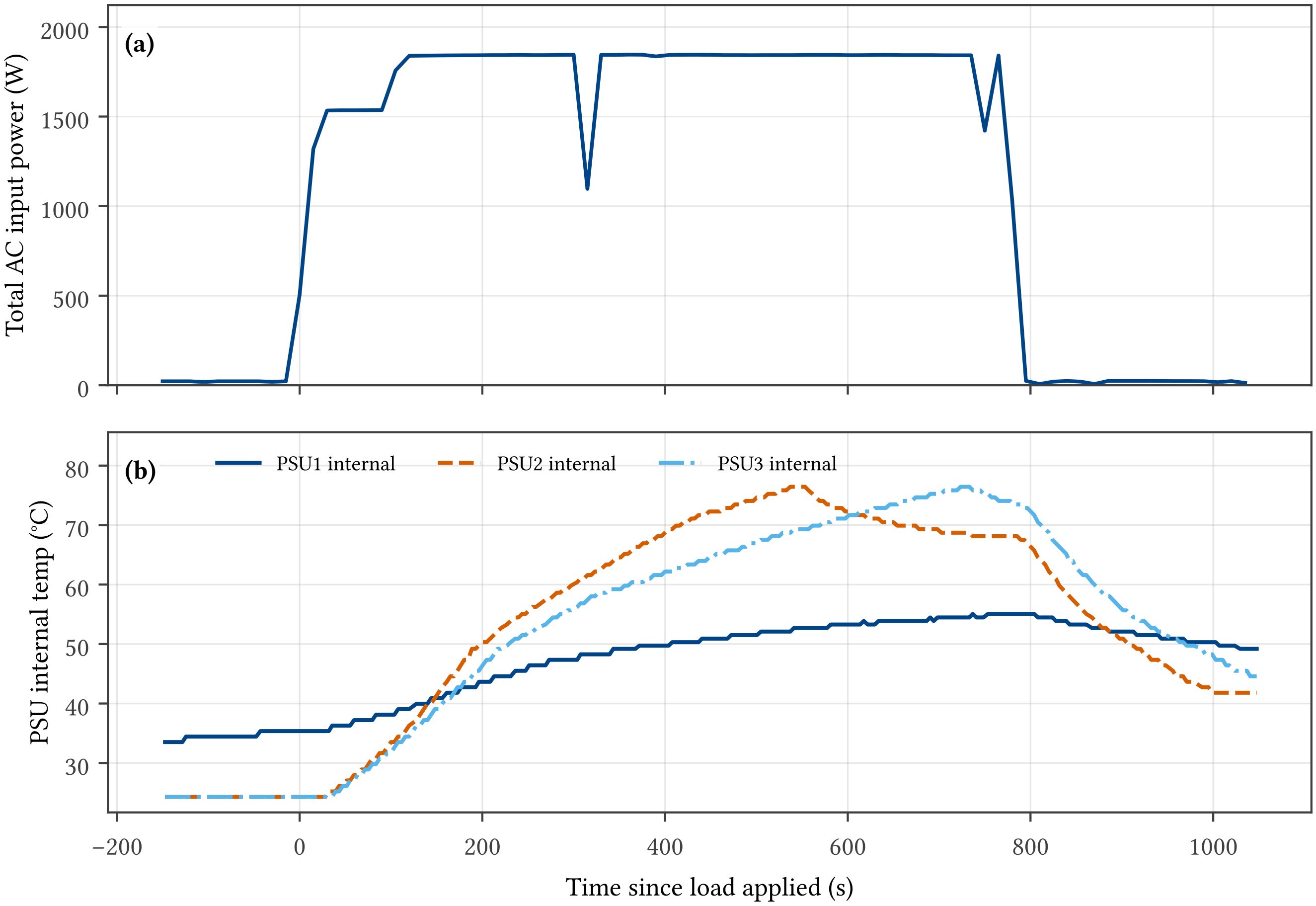

Figure 17: 13-minute open-frame stress test: (a) total AC input power and (b) PSU internal temperature.

### *Telemetry accuracy*

The telemetry data decoded from the PSU’s I2C registers is mostly consistent with the readings from the Zigbee smart outlets, the STM32 voltage meter, and our manual measurements, except the output power and efficiency at low loads. This consistency validates that the telemetry data is accurately decoded from the PSU’s I2C registers, even though the PSU’s own reported output power is inaccurate at low loads according to its datasheet [4].

### *Real workstation under compute load*

The bench tests above established behaviour across the full output range with a resistive load. However, they cannot prove that the same behaviour holds on a real machine, because:

1. The lab bench evaluated only the primary 12V output, and the auxiliary 3.3V and 5V rails were only sanity-checked with a multimeter in isolation.
2. A real-world computer is not a purely resistive load, which might lead to different transient behavior.
3. The bench tests cannot prove that ATX-interfacing behavior (e.g., reacting to PSON, or signaling PWR_OK) are accepted by a real motherboard.

So, we connected the system to a GPU workstation and completed additional tests on it.

Like the PowerRAID system, the GPU workstation also reuses decommissioned parts. For example, it uses NVIDIA Tesla V100 compute cards that were widely retired from major supercomputers (such as Summit [36] or Sierra [37]) and datacenters around 2024~2025, which remain cost-effective for research workloads.

The machine has a Huananzhi X99-AD3 motherboard, an 18-core Xeon E5-2696 v3, 128GB of DDR3 RECC memory, two V100 16GB compute cards, and one Radeon RX Vega 64 GPU solely for video output (since neither the E5 CPU nor the V100 cards have video output capabilities). The motherboard is powered by the ATX 24-pin connector, each V100 and the CPU takes a standard EPS 8-pin connector, and the Vega 64 takes two 8-pin PCIe connectors which are converted from one EPS 8-pin (a standard practice on many commercial power supplies).

**Tiered load sweep:** We stepped through 5 load levels by running compute tasks on a combination of different processors on the workstation. Each load level is held for 5 minutes, with a 2-minute warmup time before measurement. Table 4 shows the tasks and output power rising from 106.0W to 803.1W and the auto active-count policy: Slot 1 alone carries the load through dual-GPU workload (564.5W, below the 637.6W crossover), and Slot 2 is seamlessly engaged at peak load (803.1W). The bus stayed between 12.11V and 12.22V across the sweep, inside the ±5% ATX window.

Table 4: Tiered load sweep results on the workstation.

| Tier | Workload | Mean input | Mean output | 12V bus | Active # |
| --- | --- | ---: | ---: | ---: | :---: |
| Idle | OS and background processes | 124.5W | 106.0W | 12.222 V | 1 |
| CPU | 1x CPU at full load (stress-ng) | 294.0W | 264.4W | 12.188 V | 1 |
| GPU x1 | 1x V100 at full load (torch.matmul) | 403.1W | 365.8W | 12.158 V | 1 |
| GPU x2 | 2x V100 at full load (torch.matmul) | 627.6W | 564.5W | 12.114 V | 1 |
| All | 1x CPU, 2x V100 | 880.8W | 803.1W | 12.148 V | 2 |

**Idle power savings:** Research workstations often sit idle between experiments. To see how much power we could save using the auto active-count policy, we measured wall input at idle in auto mode, then repeated the measurement with all three modules manually enabled. Wall input rose from 124.5W (auto) to 148.0W (3-active), a 23.5W difference. Assuming the same 106W DC load in both cases, auto mode more than halved the system’s loss, from 42.0W to 18.5W.

**N+1 Redundancy:** We repeated the redundancy test under load, removing the AC input of one active PSU module in N+1 redundancy mode, while two V100s are running compute tasks. Figure 18 shows that Slot 3 began supplying power after Slot 1 lost AC input. Slot 2 continued supplying power during the transition, and the bus stayed above 12.10V throughout the test.

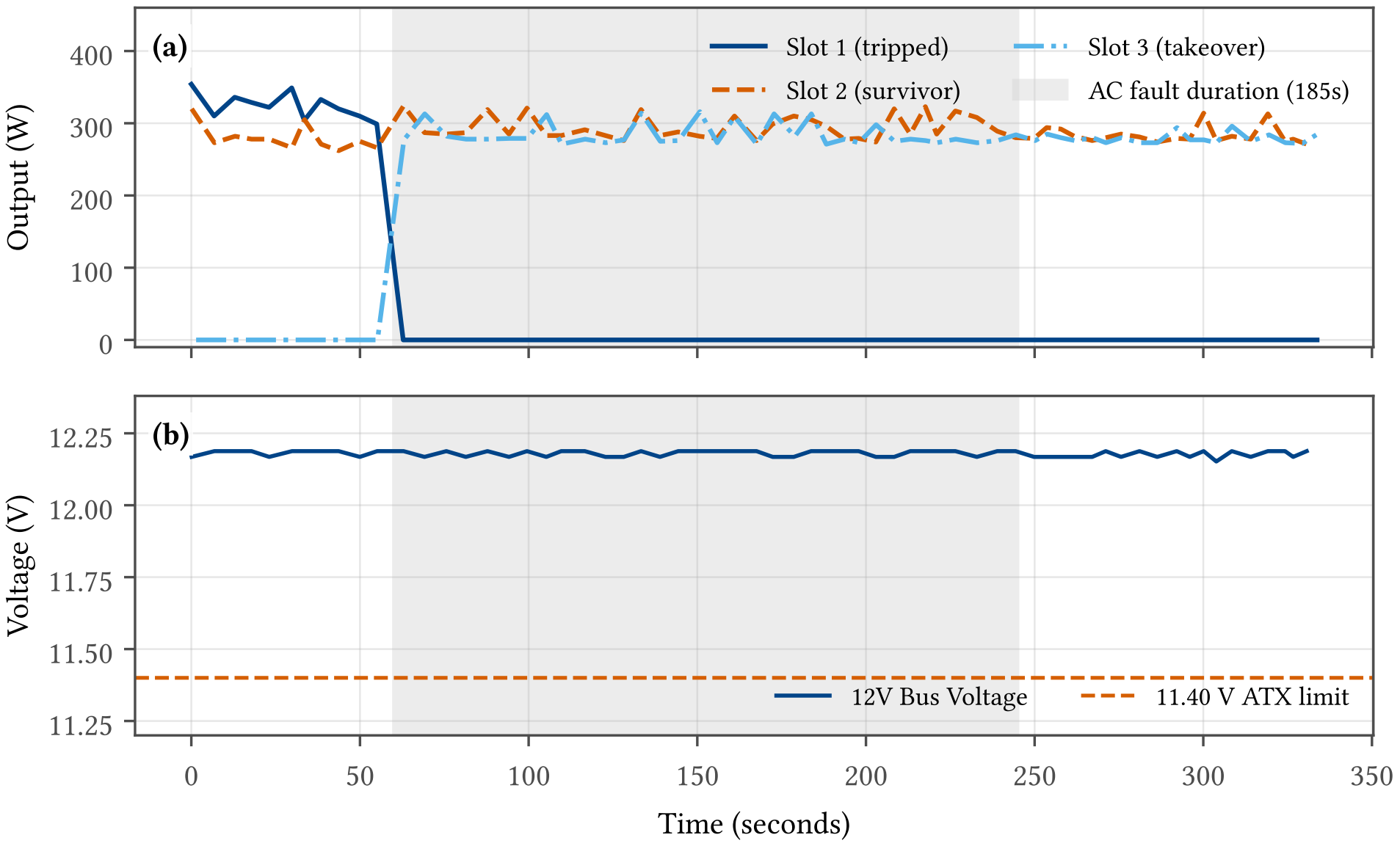

Figure 18: AC fault ride-through, showing (a) the output of the 3 PSUs and (b) the 12V shared bus voltage.

**NanoGPT training:** To test a real-world application the system was designed for, we ran one hour of nanoGPT[5] [40] (GPT-2 124M) pre-training using PyTorch [41] across 2 V100s (via distributed data parallel). Figure 19 shows the output power during training: the V100s report ~330W aggregate power draw. After excluding the first two minutes, the controller’s total DC output readings averaged 543W. Slot 1 remained active throughout training. The controller reported two active modules in 21% of telemetry samples over the full hour. The 12V bus stayed tightly regulated around 12.13V throughout. Panel (c) of Figure 19 shows the thermal response of the Slot 1 module over the hour: the internal hotspot plateaus at 56°C while the fan maintains cooling equilibrium.

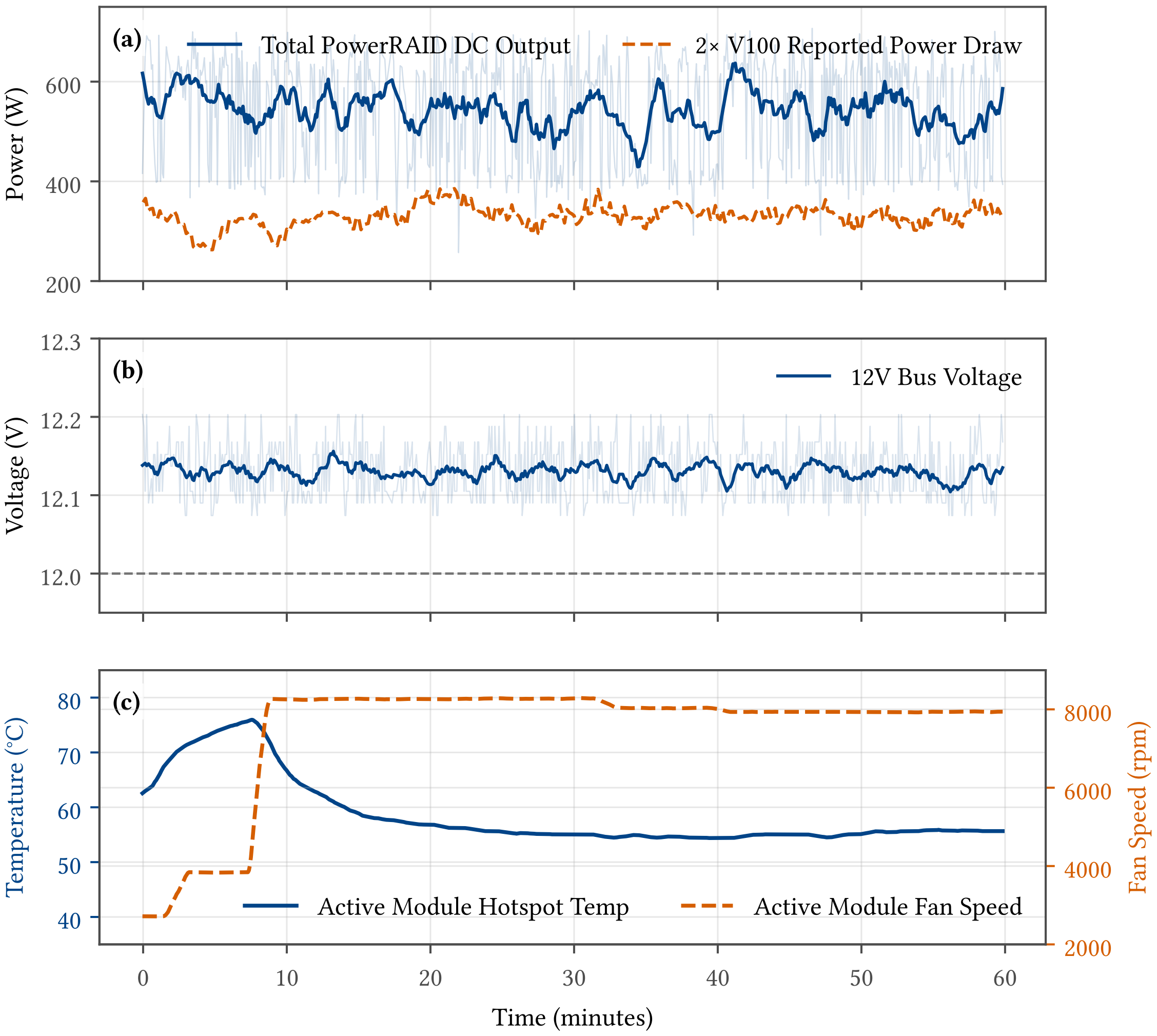

Figure 19: One hour of nanoGPT training across 2 V100s: (a) total DC and GPU power draw, (b) 12V bus voltage, and (c) Slot 1 hotspot temperature and fan speed.

**Sustained uptime:** We continued to use PowerRAID to power the workstation between experiments. The workstation ran for 34 consecutive days before we restarted it for an operating system update.

### *Limitations of evaluation methods*

One major limitation of the measurement method in the validation process is the long sample time in the PSU telemetry, the Zigbee smart outlets, and the STM32 meter.

In the fault recovery test (Figure 16), you may notice that when the second PSU is disconnected, the graph shows a crossover or intersection between the two PSUs. This is an artifact caused by the limited sample rate of the PSU

[5] nanoGPT is deprecated in favor of nanochat [38]. We kept nanoGPT because nanochat targets modern GPU architectures with bfloat16 and FlashAttention [39], which the V100 does not support.

telemetry. If the sample rate was higher, the observed graph would show a dip in one PSU then a rise in the other instead of the crossover. The independently sampled bus voltage was back at 12V by 1.33s after the first fault.

Similarly, the downward curve appearing to have a slope is also an artifact from the same underlying limitation. If the sample rate was higher, the graph would show an instantaneous drop in the output power rather than a slope.

You may also notice that some graphs show PSU internal telemetry readings, and wonder why a “faulty” PSU can still provide telemetry readings during failure scenario tests. This is because, to simulate PSU failures during these tests, we only disconnected their AC input (disabling its ability to supply DC output), but the unit itself remains connected to the backplane. The disconnected unit’s controller IC that handles telemetry readings would still be powered by the 12VSB standby rail from the surviving units. Therefore, the fault scenario we tested (AC disconnection) might lead to a different behavior from complicated real-world fault scenarios.

Finally, a similar concern is that the low sample rate of the STM32 meter will not detect very short transients. Because of this, we used a DSO-X 2024A lab oscilloscope in trigger mode to verify that the 12V bus did not experience any transients outside of the ATX ±5% tolerance during any of the redundancy recovery tests.

# 8. Conclusion

This project set out to show that retired server power supplies could be reused to power modern research workstations. The result is PowerRAID, a low-cost managed backplane that combines three retired LiteOn PS-2122-3H modules into an 1800W ATX/EPS power array with per-slot telemetry, a configurable redundancy policy, and automatic active-count selection for optimal efficiency. Measured at the load terminals, the array delivers up to 94.6% efficiency. The three active-count configurations cross over at 637.6W and 954.3W, so the auto active-count policy selects a different count below, between, and above those thresholds.

The system met the properties set out at the start of the validation experiments. During the fixed-count sweep, we reached an output capacity of 1854W. The automatic policy matched the empirically optimal count at all 18 checkpoints of an ascending and descending sweep. Redundancy was confirmed by fault injection at up to 1680W for N+1 and 860W for N+2. Both cases show the bus voltage staying inside the ATX –5% limit and the load uninterrupted. The no-redundancy fault case recovers within 1-2s of a module loss. On the real workstation, PowerRAID reduced idle power consumption by 23.5W and tracked load steps up to 803.1W while remaining in regulation. The workstation completed an hour of nanoGPT pre-training with the primary module settling at 56°C and ran for 34 consecutive days before a planned restart.

Several limitations remain to be addressed through future studies: the design has no safety or EMC certification, only one PSU vendor’s product is supported and tested, the active-count profiles are calibrated for only one PSU model at 120V, the firmware cannot alert users to faults via email or other communication channels, and the heat and lifetime consequences of repeated module switching would still need to be characterized before long-term deployment.

Finally, we have successfully closed the gap with PowerRAID, combining large power output, ATX workstation compatibility, redundancy (reliability), telemetry, efficiency, and cost-effectiveness into one open hardware system that no commercial or open hardware has fully achieved. We hope that this work will inspire others to reuse retired server parts, and we hope that the PowerRAID design will be useful to power low-budget research workstations in the future.

# 9. Credit and acknowledgements

## *CRediT author statement*

**Azalea Gui**: Conceptualization, Methodology, Software, Validation, Formal analysis, Investigation, Data curation, Writing - original draft, Visualization, Project administration.

**Mehrdad Kazerani**: Conceptualization, Supervision, Resources, Writing - review & editing, Funding acquisition.

## *Acknowledgements*

We thank the staff at the University of Waterloo Engineering Student Machine Shop (ESMS) for their guidance on drilling and tapping screw holes for the resistor load’s heatsink.

We thank the staff at the University of Waterloo Rapid Prototyping Center (RPC) for their assistance on laser-cutting the acrylic panels for the enclosure.

This research did not receive any specific grant from funding agencies in the public, commercial, or not-for-profit sectors.

## *Declaration of generative AI and AI-assisted technologies in the writing process*

During the preparation of this work, generative AI tools were used including Antigravity CLI and omp.sh harnesses, powered by Gemini, DeepSeek, Kimi, and GPT models.

In the writing process, these tools have assisted with manuscript copy-editing, format migration from the publisher’s LaTeX template to Typst, and scripting for database querying and data visualization.

Outside of the writing process, these tools have assisted with firmware development, web portal implementation, review of the schematic and PCB design before fabrication, and scripting for experiments.

All physical hardware designs, firmware code, telemetry data, and manuscript contents have been reviewed, verified, and validated in physical experiments by the authors, who take full responsibility for the content and integrity of the published article.

# Appendix A: Surface-mount component bill of materials

The following table details all 47 surface-mount component lines soldered onto the PowerRAID V2 backplane substrate, corresponding to the SMT Components line item (75.00 CNY) in the Bill of Materials Summary.[6]

Table A.1: Appendix A: Surface-mount components soldered onto the PowerRAID backplane.

| Designator | Component | # | Unit cost (CNY) | Total cost (CNY) | Source of materials |
|---|---|---:|---:|---:|---|
| BOOT1, EN1 | TS-1088-AR02016 SMD tactile button | 2 | 0.3140 | 0.63 | JLCPCB C720477 |
| C1, C411–C415, C707, C708 | 22uF 16V X7R 1206 MLCC | 8 | 0.2000 | 1.60 | Taobao 729570473989 |
| C511–C515 | 47uF 16V X7R 1206 MLCC | 5 | 0.2300 | 1.15 | Taobao 729570473989 |
| C402–C404, C502–C504, C701, C702 | 10uF 25V X7R 1206 MLCC | 8 | 0.1500 | 1.20 | Taobao 552544142182 |
| C401, C501 | 100uF 16V solid polymer capacitor | 2 | 1.5800 | 3.16 | Taobao 595184850479 |
| C101, C102, C601 | 100nF 16V X7R 0402 MLCC | 3 | 0.0274 | 0.08 | JLCPCB C1525 |
| C2, C405, C410, C505, C510, C703, C705 | 100nF 50V X7R 0603 MLCC | 7 | 0.0751 | 0.53 | JLCPCB C14663 |
| C201 | 10uF 16V tantalum capacitor | 1 | 1.1610 | 1.16 | JLCPCB C7171 |
| C3, C704 | 1uF 50V X5R 0603 MLCC | 2 | 0.4630 | 0.93 | JLCPCB C15849 |
| C406, C506 | 1uF 50V X7R 0805 MLCC | 2 | 0.2440 | 0.49 | JLCPCB C28323 |
| C407, C507 | 100pF 50V C0G 0402 MLCC | 2 | 0.0237 | 0.05 | JLCPCB C1546 |
| C408, C5, C508 | 10nF 50V X7R 0402 MLCC | 3 | 0.0303 | 0.09 | JLCPCB C15195 |
| C409, C509 | 100nF 16V X7R 0402 MLCC | 2 | 0.0274 | 0.05 | JLCPCB C1525 |
| C706 | 15pF 50V C0G 0603 MLCC | 1 | 0.0695 | 0.07 | JLCPCB C1644 |
| COP* | SMT red copper busbars (35x8x1mm) | 13 | 1.0923 | 14.20 | JLCPCB C18548299 |
| D1 | 1N5819WS 1A 40V Schottky diode | 1 | 0.0800 | 0.08 | JLCPCB C191023 |
| ESP32 | ESP32-S3-WROOM-1-N16R8 module (N8R8 will work as well) | 1 | 12.3000 | 12.30 | Taobao 1039569316671 |
| L701 | 3.3uH 16.15A SMD power inductor | 1 | 1.1022 | 1.10 | LCSC C47327358 |
| LED1–LED3 | Yellow 0603 SMD LED | 3 | 0.0118 | 0.04 | Taobao 521438729731 |
| LED_FAULT1 | Red 0603 SMD LED | 1 | 0.0098 | 0.01 | Taobao 521438729731 |
| LED_PWR1 | Green 0603 SMD LED | 1 | 0.0108 | 0.01 | Taobao 521438729731 |
| R1, R2, R402, R502, R611, R612, R701 | 10k 0402 1% resistor | 7 | 0.0205 | 0.14 | JLCPCB C25744 |
| R10, R11, R111, R121, R131, R22, R24, R3, R4 | 5.1k 0402 1% resistor | 9 | 0.0134 | 0.12 | JLCPCB C25905 |

[6] For readers of printed copies who cannot click hyperlinks, you can access LCSC parts via `https://www.lcsc.com/product-detail/{SKU}.html` and Taobao parts via `https://item.taobao.com/item.htm?id={ID}`.

| | | | | | |
|---|---|---:|---:|---:|---|
| R112–R114, R122, R123, R132, R134, R5–R9 | 330 0603 1% resistor | 12 | 0.0143 | 0.17 | JLCPCB C23138 |
| R12, R601–R604, R702 | 100k 0603 1% resistor | 6 | 0.0187 | 0.11 | JLCPCB C25803 |
| R13, R609 | 82k 0603 1% resistor | 2 | 0.0153 | 0.03 | JLCPCB C23254 |
| R403 | 1.69k 0603 1% resistor | 1 | 0.0074 | 0.01 | LCSC C2933157 |
| R404 | 6.8k 0603 1% resistor | 1 | 0.0130 | 0.01 | JLCPCB C23212 |
| R406 | 270 0603 1% resistor | 1 | 0.0143 | 0.01 | JLCPCB C22966 |
| R407 | 2.2 0603 1% resistor | 1 | 0.0202 | 0.02 | JLCPCB C22939 |
| R503 | 2k 0603 1% resistor | 1 | 0.0135 | 0.01 | JLCPCB C22975 |
| R504 | 5.76k 0603 1% resistor | 1 | 0.0081 | 0.01 | LCSC C2933239 |
| R506 | 432 0603 1% resistor | 1 | 0.0053 | 0.01 | LCSC C2933220 |
| R507 | 10 0603 1% resistor | 1 | 0.0194 | 0.02 | JLCPCB C22859 |
| R605 | 220k 0603 1% resistor | 1 | 0.0089 | 0.01 | JLCPCB C22961 |
| R606 | 8.2k 0603 1% resistor | 1 | 0.0195 | 0.02 | JLCPCB C25981 |
| R607 | 51k 0402 1% resistor | 1 | 0.0111 | 0.01 | JLCPCB C25794 |
| R608 | 4.7k 0402 1% resistor | 1 | 0.0152 | 0.02 | JLCPCB C25900 |
| R610 | 12k 0603 1% resistor | 1 | 0.0173 | 0.02 | JLCPCB C22790 |
| R703 | 121k 0603 1% resistor | 1 | 0.0098 | 0.01 | LCSC C25809 |
| R704 | 22k 0402 1% resistor | 1 | 0.0135 | 0.01 | JLCPCB C25768 |
| U1 | TI TXS0102DCUR level shifter | 1 | 1.2052 | 1.21 | LCSC C53434 |
| U2 | AMS1117-3.3 LDO regulator | 1 | 1.3390 | 1.34 | JLCPCB C6186 |
| U4, U5 | NAE12S20-C 20A buck module | 2 | 4.0000 | 8.00 | Taobao 797810941501 |
| U6 | TI TPS386000 quad supervisor | 1 | 17.2300 | 17.23 | JLCPCB C702221 |
| U7 | TI TPS56628 12V to 5VSB buck | 1 | 7.0900 | 7.09 | JLCPCB C485522 |
| USB1 | Type-C 16-pin mid-mount receptacle | 1 | 0.4323 | 0.43 | LCSC C2765186 |